\documentclass[12pt,a4paper]{article}
\usepackage[numbers,sort&compress]{natbib}
\usepackage{amsmath,amssymb,tabularx}
\usepackage{graphicx}
\usepackage[title]{appendix}
\usepackage{verbatim}
\usepackage{titlesec}
\titlelabel{\thetitle.\quad}
\usepackage{bm}
\usepackage{subcaption}
\usepackage{dsfont}
\usepackage{color}
\usepackage{physics}
\usepackage{slashed}
\usepackage[svgnames]{xcolor}
\usepackage{hyperref}
\usepackage{hyperref}
\hypersetup{
	colorlinks,
	citecolor=blue,
	filecolor=blue,
	linkcolor=blue,
	urlcolor=blue
}
\usepackage{caption}
\usepackage{indentfirst}
\usepackage{microtype}
\usepackage{ctable}
\newcommand{\bx}{\textbf{x}}

\newcommand\varpm{\mathbin{\vcenter{\hbox{%
				\oalign{\hfil$\scriptstyle+$\hfil\cr
					\noalign{\kern-.3ex}
					$\scriptscriptstyle({-})$\cr}%
}}}}
\newcommand\varmp{\mathbin{\vcenter{\hbox{%
				\oalign{$\scriptstyle({+})$\cr
					\noalign{\kern-.3ex}
					\hfil$\scriptscriptstyle-$\hfil\cr}%
}}}}
\newcommand{\nn}{\nonumber}
\allowdisplaybreaks
\newcommand{\bea}{\begin{eqnarray}}
\newcommand{\eea}{\end{eqnarray}}
\newcommand{\ba}{\begin{align}}
\newcommand{\ea}{\end{align}}
\newcommand{\bp}{\textbf{p}}
\newcommand{\bq}{\textbf{q}}

\newcommand{\bn}{\textbf{n}}

\begin{document}
\title{
\begin{flushright}
\ \\*[-80pt] 
\begin{minipage}{0.2\linewidth}
\normalsize

HUPD-2611 \\*[5pt]
\end{minipage}
\end{flushright}
{\Large 
\textbf{CP-odd Observables from Subleading Majorana Mass Effects in Neutrino Oscillations}
\\*[5pt]} }
\author{\normalsize
\centerline{
Nicholas J. Benoit $^{1}$
\footnote{njbenoit@hiroshima-u.ac.jp},
\ Takuya Morozumi$^{2,3 }$ 
\footnote{morozumi@hiroshima-u.ac.jp},
\ Tomoharu Tahara $^{2}$
\footnote{t-tomoharu@hiroshima-u.ac.jp}}  \\ \normalsize
\centerline{
}
\\*[10pt]
\centerline{
\begin{minipage}{\linewidth}
\begin{center}
$^1${\it \small
Institute of Physics, Academia Sinica, Taipei, 11529, Taiwan} \\*[5pt]
$^2${\it \small
Physics Program, Graduate School of Advanced Science and Engineering, Hiroshima University,\\ Higashi-Hiroshima 739-8526, Hiroshima, Japan} \\*[5pt]
$^3${\it \small
Core of Research for the Energetic Universe, Hiroshima University, \\ Higashi-Hiroshima 739-8526, Hiroshima, Japan} \\*[5pt]
\end{center}
\end{minipage}}
\\*[50pt]}
\date{
\centerline{\small \bf Abstract}
\begin{minipage}{0.9\linewidth}
\medskip
\medskip
\small
Neutrino oscillations provide clear evidence that neutrinos are massive and mixed particles. 
In the standard quantum-mechanical description, oscillations arise from an interference among mass eigenstates and successfully account for existing data. 
However, within this single-particle framework, the Majorana phases of the leptonic mixing matrix do not appear in vacuum oscillation probabilities. This naturally raises the question of whether a quantum field theoretical treatment of Majorana neutrinos can lead to observable effects of Majorana phases.
In this work, we study neutrino oscillations in a quantum field theoretical framework that explicitly incorporates the Bogoliubov structure induced by the Majorana mass term. In our study of the one-flavor case, we found that the time evolution of a neutrino state includes lepton-number-violating pair components generated from the vacuum, which give extra contributions to the oscillation probability. These effects disappear in the ultra-relativistic limit, but become relevant at order $(m/E)^2$ in non-relativistic regime.
We extend the one-flavor formulation to the realistic three-flavor case and show that flavor mixing together with lepton-number violation opens additional pair-creation channels and generates new interference effects. We then identify time-dependent CP-odd asymmetries associated with these pair components. Our results show that these asymmetries depend explicitly on the Majorana phases, including their signs, providing a new probe of CP-violation originated from Majorana nature of neutrinos beyond the conventional oscillation framework.
\end{minipage}
}
\begin{titlepage}
\maketitle
\thispagestyle{empty}
\end{titlepage}
\counterwithin*{equation}{section}
\renewcommand\theequation{\thesection.\arabic{equation}}
\section{Introduction}\label{sec:introduction}
Neutrino flavor oscillations originate from neutrino mixing, as theoretically developed in early works \cite{Pontecorvo:1957qd,Maki:1962mu}. 
They have been firmly established by a wide range of experiments \cite{Super-Kamiokande:1998kpq,SNO:2002tuh,KamLAND:2002uet, DayaBay:2012fng}, providing compelling evidence for physics beyond the Standard Model. 
The resulting three-flavor oscillation framework is successfully described by the conventional quantum-mechanical treatment based on coherent superpositions of mass eigenstates \cite{Fukugita:1993fr,Fukugita:2003en}.

Despite this phenomenological success, the fundamental nature of neutrino masses remains unresolved. 
In particular, whether neutrinos are Dirac or Majorana fermions is one of the central open questions in neutrino physics. 
The theory of massive Majorana neutrinos was reformulated in terms of a two-component field by Case \cite{Case:1957zza}. 
If neutrinos are Majorana particles, total lepton number is not conserved and the leptonic mixing matrix contains additional physical phases, known as Majorana phases
\cite{Schechter:1980gr,Bilenky:1980cx,Doi:1980yb,Bilenky:1987ty}.
However, within the standard quantum-mechanical treatment of neutrino flavor oscillations in vacuum, these Majorana phases cancel in flavor transition probabilities \cite{Bilenky:1980cx,Giunti:2007ry,Giunti:2010ec}.
Consequently, conventional flavor oscillation experiments are generally considered insensitive to the Majorana nature of neutrinos.
In contrast to the flavor oscillation probability, lepton-number-violating observables such as the neutrinoless double beta decay rate depends on Majorana phases \cite{Doi:1985dx,PDGNeutrino2026,Rodejohann:2011mu,Vergados:2012xy,DellOro:2016tmg,Agostini:2022zub}.
Majorana phase dependence has also been investigated in neutrino-antineutrino oscillations \cite{Schechter:1980gk}. In particular, Refs.\cite{Xing:2013ty,Xing:2013woa} calculated CP-violating asymmetries of neutrino-antineutrino oscillations in such oscillations within the three-flavor framework. 
These asymmetries are sensitive to the sign of Majorana phase.
The sensitivity of lepton-number-violating processes such as $\mu^-\to e^+$ conversion to Majorana phases has also been studied \cite{Dery:2024lem}.
These studies illustrate that the role of Majorana phases depends on the physical processes and transition probabilities under consideration.

To further investigate the effects of Majorana mass terms on neutrino oscillation phenomena, it is important to examine the time evolution of neutrino states and the associated vacuum structure with Quantum field theory (QFT). 
Previous QFT studies \cite{Blasone:1995zc,Blasone:1998hf,Fujii:1998xa,Blasone:2002wp} have built a Fock space for flavor states in a vacuum that is related through the Bogoliubov transformation \cite{Bogolyubov:1958km} to the vacuum associated with the mass eigenstates (mass-eigenstate vacuum).
The corresponding framework has also been extended to three-flavor Dirac neutrino mixing and CP-violating effects \cite{Blasone:2002jv}.
 Approaches without flavor states \cite{Grimus:1996av,Beuthe:2001rc,Akhmedov:2010ms} have also been developed in which the production and detection processes of neutrinos are considered in addition to the propagation of neutrinos. 
In the non-relativistic region, the approaches with flavor states \cite{Kimura:2021qlh,Bittencourt:2022hwn,Bittencourt:2024yxi,Morozumi:2025gmw} show a characteristic time dependence for the neutrino oscillation probability that is absent in the approaches \cite{Smirnov:2025wax,Akhmedov:2025enm} with the mass-eigenstate vacuum. 
These studies highlight the importance of specifying the states, vacuum, and observables used to describe neutrino oscillations.

For Majorana neutrinos, the time evolution of lepton numbers in the presence of Majorana mass terms has also been investigated within QFT \cite{Adam:2021qiq,Adam:2021vbl,SalimAdam:2021suq,Morozumi:2022mqh,Benoit:2022qmt}.
Since the Majorana mass term does not conserve lepton number, states defined with respect to lepton number are not generally eigenstates of the Hamiltonian. 
Their time evolution can therefore involve transitions between states with different lepton numbers. 
In this framework, the vacuum defined with respect to lepton number is related to the mass-eigenstate vacuum through Bogoliubov transformations \cite{Morozumi:2022mqh}.
Its nontrivial time evolution provides a basis for investigating transitions involving multi-particle states.

Building on these studies, we developed a QFT formulation of Majorana neutrino oscillations in the one-flavor case \cite{Morozumi:2025gmw}.
Starting from the Majorana Lagrangian, the time evolution of the operators and states was derived, and transition probabilities between states with different lepton numbers were obtained. 
In particular, the Majorana mass term gives rise to transitions involving (anti)neutrino-pair creation.
Starting with an initial one-particle state $\nu(\bp)$ with lepton number $+1$, the transition to a three-particle state $\nu(\bp)+\bar{\nu}(\bp)\bar{\nu}(-\bp)$ with lepton number $-1$ occurs. 
The nontrivial time evolution of the vacuum also produces multi-particle components. This formulation thus describes the time dependence of lepton number in terms of transition probabilities while accounting for the additional states arising from the Majorana mass term.

These observations naturally raise the following question: \textit{How do Majorana phases manifest themselves in neutrino oscillation phenomena when the multi-particle structure induced by the Majorana mass term is properly taken into account?}

Addressing this question requires an extension of the one-flavor framework to three flavors.
In the three-flavor case, multiple mass eigenstates contribute to the time evolution, and their interference can depend on the complex phases of the leptonic mixing matrix.
Moreover, the additional multi-particle states can have different flavor combinations, leading to transition channels that are absent in the one-flavor framework. 
The extension therefore allows us to investigate the interplay between flavor mixing and the Majorana mass in transition probabilities and CP asymmetries.

In this paper, we extend the one-flavor QFT formulation \cite{Morozumi:2025gmw} to three-flavor Majorana neutrinos by deriving the time evolution of flavor operators and constructing the vacuum defined with respect to lepton numbers. 
We then calculate transition probabilities, including contributions from multi-particle final states generated by neutrino-pair and antineutrino-pair creation.
We examine the unitarity relations and the total Lepton number for the three-flavor case. 
By comparing CP-conjugate processes involving multi-particle final states, we derive CP asymmetries that can depend on Majorana phases through interference effects and investigate the time dependence of these asymmetries for different flavor combinations and neutrino mass orderings. 
Finally, we analyze their time dependence by decomposing them from low frequency modes to high frequency modes.

The outline of this paper is as follows.
In section \ref{sec: def vaccum}, we derive the time evolution of flavor operators and introduce the vacuum defined with respect to lepton number. 
In section \ref{sec:Probability}, we derive flavor oscillation probabilities based on the time evolution of the operators and states.  
Focusing on corrections up to the order $(m/E)^2$, we derive oscillation probabilities including three-particle states. We also examine the unitarity relations and the total Lepton number.
In section \ref{sec:Majorana Phase}, we analyze CP-conjugate processes and derive CP asymmetries that depend on Majorana phases. 
We then investigate their time dependence for both neutrino mass orderings and divide them from low frequency component to high frequency component.
Finally, in section \ref{sec:Conclusion}, we summarize our results and discuss the energy regime in which Majorana mass effects may become relevant in neutrino oscillation phenomena.
In Appendix \ref{sec:appendix CP transformation}, we summarize the CP transformation properties of the neutrino field.
In Appendix \ref{sec:Rotational Symmetry}, we demonstrate the rotational invariance of the transition probabilities under a rotation that reverses the momentum direction.

\section{Time evolution of operators and vacuum eigenstate with lepton number}\label{sec: def vaccum} 
In this section, we discuss the operators and the vacuum state defined with respect to the lepton number. 
Hereafter we refer to the vacuum state as the null lepton number vacuum, which differs from the ordinary mass eigenstate vacuum, i.e. the ground-state. 
The null lepton number vacuum is related to the mass eigenstate vacuum through a Bogoliubov transformation \cite{Morozumi:2022mqh}, which arises from the non-commutativity of the lepton number operator and the Hamiltonian. 
In the ultra-relativistic limit, these two vacua become equivalent, and the null lepton number vacuum becomes time-independent. 
In the non-relativistic regime, however, the Majorana mass term implies that a state with definite lepton number no longer has definite energy. 
As a result, the operators and vacua defined with respect to lepton number acquire nontrivial time dependence. 
We derive the time evolution of these operators and vacua.
\subsection{Set-up}
In Ref.~\cite{Morozumi:2025gmw}, we began with the simplest system, namely a one-flavor Majorana neutrino. 
In the present work, we extend the discussion to the three-flavor case. 
For three flavors, the system is described by the following Lagrangian:
\begin{align}
    \mathcal{L}^M &= \overline{\nu_{L\alpha}}i\gamma^\mu\partial_\mu\nu_{L\alpha}-\frac{1}{2}\left(\overline{(\nu_{L\alpha})^C}m_{\alpha\beta}\nu_{L\beta}
    +\overline{\nu_{L\alpha}}(m^*_{\alpha\beta})(\nu_{L\beta})^C\right) \label{L^M}
\end{align}
where $m_{\alpha\beta}$ is the Majorana mass matrix. Greek indices such as $\alpha$ and $\beta$ denote the neutrino flavors $e,\mu,\tau$. In flavor basis, the Majorana mass matrix $m_{\alpha\beta}$ is complex symmetric and can be expressed in terms of neutrino mass eigenvalues $m_i$ $(i=1,2,3)$ and the Pontecorvo-Maki-Nakagawa-Sakata (PMNS) mixing matrix $U$ \cite{Pontecorvo:1957qd,Maki:1962mu} as
\begin{align}
m_{\alpha\beta} = \sum_{i=1}^3 U^*_{\alpha i} m_i U^*_{\beta i}.
\end{align}
The PMNS matrix $U$ also relates The left-handed neutrino fields in the flavor basis $\nu_{L\alpha}$ to those in the mass basis $\nu_{Li}$,
\begin{align}
\nu_{L\alpha}(t, \bx) = \sum_iU_{\alpha i}\nu_{Li}(t, \bx) .   
\end{align}
For the case of Majorana neutrinos, we adopt the following decomposition of the lepton mixing matrix into the Cabibbo–Kobayashi–Maskawa (CKM)-like part $V$ and the Majorana phase matrix $P_M$. 
\begin{align}
    U = VP_M
\end{align}
In terms of the matrix element, it is written as
\begin{align}
    U_{\alpha n}=V_{\alpha n}e^{i\phi_n},
\end{align}
where $\phi_n$ denotes the phase associated with the $n$-th diagonal element of the Majorana phase matrix,
\begin{align}
    P_M = \begin{pmatrix}
e^{i\phi_1} & 0 & 0 \\
0 & e^{i \phi_{2}} & 0 \\
0 & 0 & e^{i \phi_{3}}
\end{pmatrix}.
\end{align}
Only phase differences are physical, and one may choose a different basis, for example,
$\phi_1=0$, $\phi_2=\alpha_{21}/2$, and $\phi_3=\alpha_{31}/2$. Then the PMNS matrix $U$ is given by
\begin{align}
U &= VP_M \nn \\
  &= \begin{pmatrix}
        1 & 0 & 0 \\
0 & c_{23} & s_{23} \\
0 & -s_{23} & c_{23}
    \end{pmatrix}
    \begin{pmatrix}
    c_{13} & 0 & s_{13} e^{-i \delta} \\
0 & 1 & 0 \\
-s_{13} e^{i \delta} & 0 & c_{13}
    \end{pmatrix}
\begin{pmatrix}
c_{12} & s_{12} & 0 \\
-s_{12} & c_{12} & 0 \\
0 & 0 & 1
\end{pmatrix}
\begin{pmatrix}
1 & 0 & 0 \\
0 & e^{i \frac{\alpha_{21}}{2}} & 0 \\
0 & 0 & e^{i \frac{\alpha_{31}}{2}}
\end{pmatrix} , \label{PMNS}
\end{align}
where $s_{ij}=\sin\theta_{ij}$ and $c_{ij}=\cos\theta_{ij}$ $(ij=12,13,23)$. 
Here $\theta_{12}$, $\theta_{13}$, and $\theta_{23}$ are the three neutrino mixing angles, $\delta$ is the Dirac CP-violating phase, $\alpha_{21}$ and $\alpha_{31}$ are the Majorana phases. 
The matrix $V$ is independent of Majorana phases and is written in terms of the three neutrino mixing angles and Dirac CP-violating phase. 

The mass-basis fields $\nu_{Li}$ and their charge conjugates define the corresponding massive Majorana fields, 
\begin{align}
  \psi_{M i}(\mathbf{x}, t) &= \nu_{Li}(t, \mathbf{x}) + \left(\nu_{Li}(t, \mathbf{x})\right)^C  \nn \\
  &= U^*_{\alpha i}\nu_{\alpha L}(t, \mathbf{x}) + U_{\alpha i}\left(\nu_{\alpha L}(t, \mathbf{x})\right)^C. \label{relation_Phi&nu}
\end{align}
Since $\psi_{M i}(\mathbf{x}, t)$ carries a definite mass $m_i$, it can be expanded in terms of massive spinors and the corresponding creation and annihilation operators as,
\begin{equation}
\psi_{M i}(\mathbf{x}, t)=\sum_{\bp\ne {\bf 0}} 
\sum_{\lambda= \pm}\left(a_{M i}(\mathbf{p}, \lambda) u_{i}(\mathbf{p}, \lambda) e^{-i\left(E_{i}(\bp) t-\mathbf{p} \cdot \mathbf{x}\right)}+a_{M i}^{\dagger}(\mathbf{p}, \lambda) v_{i}(\mathbf{p}, \lambda) e^{i\left(E_{i}(\bp) t-\mathbf{p} \cdot \mathbf{x}\right)}\right), \label{Phi_M}
\end{equation} 
where $E_i(\mathbf{p})=\sqrt{|\bp|^2+m_i^2}$ and $\lambda$ denotes the helicity.
We call $a_{M i}(\mathbf{p}, \lambda)$, the operator for the one-particle state with definite energy and helicity as the mass eigenstate operator.
Putting the system into the box of side length $l$, the momentum using periodic boundary conditions is parametrized as  $p^i=\frac{2\pi n^i}{l}, i=1 \sim 3$ where $(n^1,n^2,n^3)\ne (0,0,0)$
is a set of the integers. 
Summation over the momentum implies the summation over the integers. 
Therefore, in the large volume limit,
\begin{equation}
\sum_{\bp\ne {\bf 0}}\equiv\sum_{n^1} \sum_{n^2} \sum_{n^3}=
\int^{\prime} \frac{ \Omega d^{3} \mathbf{p}  }{(2 \pi)^{3} }
\end{equation}
 with $\Omega=l^3$.
$\int'$ denotes that the zero-momentum mode is excluded from the integration. The reason for the exclusion is explained in Appendix A of \cite{Morozumi:2025gmw}.
In the expansion Eq.\eqref{Phi_M}, the operators are normalized as, 
\begin{align}
&\{a_{Mi}(\bp,\lambda),a_{Mj}^{\dagger}(\bq,\lambda')\}
=
\delta_{ij}\,\delta_{\lambda\lambda'}\,\delta_{\bp\bq},
\end{align}
where $\delta_{\bp\bq}=0$ for $\bp \ne \bq$ and $\delta_{\bp\bp}=1$, 
while the spinors are normalized as,
\begin{equation}
u_i({\bf p},\lambda)^\dagger u_i({\bf p},\lambda)=v_i({\bf p},\lambda)^\dagger v_i({\bf p},\lambda)=\frac{1}{\Omega}.
\end{equation}
For the purpose of constructing states with definite lepton numbers, it is convenient to expand both the mass basis field and the flavor basis field of \eqref{relation_Phi&nu} in terms of massless spinors and the corresponding creation and annihilation operators. 
In the three-flavor case, the plane-wave expansions of the mass basis fields $\nu_{Li}$ and the  flavor basis field $\nu_{L\alpha}$ were derived in~\cite{SalimAdam:2021suq} and are given by,
\begin{align}
\nu_{Li}(t, \mathbf{x})= &  \sum_{\bp\ne {\bf 0}} \left(a_i(\mathbf{p}, t) u_{L}(\mathbf{p}) e^{i \mathbf{p} \cdot \mathbf{x}}+b_i^{\dagger}(\mathbf{p}, t) v_{L}(\mathbf{p}) e^{-i \mathbf{p} \cdot \mathbf{x}}\right), \label{nuLi} \\
\nu_{L\alpha}(t, \bx)= & \sum_{\bp\ne {\bf 0}}  \left(a_\alpha(\mathbf{p}, t) u_{L}(\mathbf{p}) e^{i \mathbf{p} \cdot \mathbf{x}}+b_\alpha^{\dagger}(\mathbf{p}, t) v_{L}(\mathbf{p}) e^{-i \mathbf{p} \cdot \mathbf{x}}\right) .\label{nuLa} 
\end{align}
Using Eqs.(\ref{nuLa}) and (\ref{nuLi}) in Eq.(\ref{relation_Phi&nu}), the operators in the flavor basis are related to the corresponding mass basis operators.
\begin{align}
    a_\alpha(\mathbf{p}, t) = U_{\alpha i}a_i(\mathbf{p}, t) ,\quad b_\alpha(\mathbf{p}, t) = U^*_{\alpha i}b_i(\mathbf{p}, t) .
\end{align}
The massless spinors $u_L(\bp)$ and $v_L(\bp)$, as given in~\cite{SalimAdam:2021suq}, include the modified normalization factor,
\begin{align}
    &u_L(\bp)=-v_L(\bp)=\frac{1}{\sqrt{\Omega}}
    \begin{pmatrix}
      0 \\
      \phi_-(\bn)
    \end{pmatrix}, \label{spinors}\\
    &\bn\cdot \boldsymbol{\sigma}\phi_{\pm}(\bn)=\pm\phi_{\pm}(\bn), \qquad \bn=\frac{\bp}{|\bp|}
\end{align}
where the two-component spinors $\phi_{\pm}(\bn)$ are defined in terms of the polar angle $\theta$ and the azimuthal angle $\phi$ specifying the direction of the momentum $\bp$ as
\begin{align}
  \phi_{+}(\bn) = \begin{pmatrix}
      e^{-\frac{i\phi}{2}}\cos{\frac{\theta}{2}} \\
      e^{\frac{i\phi}{2}}\sin{\frac{\theta}{2}}
  \end{pmatrix} ,\quad 
  \phi_{-}(\bn) = \begin{pmatrix}
      -e^{-\frac{i\phi}{2}}\sin{\frac{\theta}{2}} \\
      e^{\frac{i\phi}{2}}\cos{\frac{\theta}{2}}
  \end{pmatrix}, \label{phi_n}
\end{align}
\begin{align}
  \phi_{+}(-\bn)=i\phi_{-}(\bn) &, \quad \phi_{-}(-\bn)=-i\phi_{+}(\bn), \label{phi_pm} \\
  -i\sigma^2\phi_{+}^*(\bn) = -\phi_{-}(\bn)&, \quad -i\sigma^2\phi^*_{-}(\bn)= \phi_{+}(\bn). \label{Iphi_pm}
\end{align}
The equal-time anticommutation relations satisfied by the annihilation and creation operators associated with  those in the mass and flavor bases:
\begin{align}
 &\{a_i(\pm\bp,t),a_j^{\dagger}(\pm\bq,t)\}
=
\{b_i(\pm\bp,t),b_j^{\dagger}(\pm\bq,t)\}
=
\delta_{ij}\,\delta_{\bp\bq},\\  
&\{a_{\alpha}(\pm\bp,t),a_{\beta}^{\dagger}(\pm\bq,t)\}
=
\{b_{\alpha}(\pm\bp,t),b_{\beta}^{\dagger}(\pm\bq,t)\}
=
\delta_{\alpha\beta}\,\delta_{\bp\bq},
\end{align}
with all other anticommutators vanishing. In the above equations, we split the momentum region into two hemisphere regions $A$ and $\bar{A}$ and assume $+{\bp}$ and $+{\bq}$ belong to $A$ region. 

We now introduce the lepton-number operators in the mass basis and flavor basis. Following Ref.~\cite{SalimAdam:2021suq}, they are defined by
\begin{align}
    L_i(t) &= \int d^3x :\overline{\nu_{Li}}(t, \bx)\gamma_0\nu_{Li}(t, \bx): = \sum_{\bp\ne {\bf 0}}\left[a_i^\dagger(\bp,t)a_i(\bp,t)-b_i^\dagger(\bp,t)b_i(\bp,t)\right],\\
    L_\alpha(t) &= \int d^3x :\overline{\nu_{L\alpha}}(t, \bx)\gamma_0\nu_{L\alpha}(t, \bx): = \sum_{\bp\ne {\bf 0}} \left[a_\alpha^\dagger(\bp,t)a_\alpha(\bp,t)-b_\alpha^\dagger(\bp,t)b_\alpha(\bp,t)\right].
\end{align}
The time evolution of the operators is governed by the Hamiltonian corresponding to the Lagrangian in Eq.\eqref{L^M}. 
In terms of the expansion Eq.\eqref{nuLi}, it is given by
\begin{align}
    H &= \sum_{\textbf{p}\in A}\sum_{i=1}^3 h_i(\textbf{p},t),
\label{eq:Hamiltonian}
\end{align}
\begin{align}
    h_i(\bp,t) &= |\bp|[N_{i}^{\nu}(\bp,t)+N_{i}^{\bar{\nu}}(\bp,t)+N_{i}^{\nu}(-\bp,t)+N_{i}^{\bar{\nu}}(-\bp,t)] \nn \\
    &-im_i[B_{i}^{\nu}(\bp,t)+B_{i}^{\bar{\nu}}(\bp,t) - B^{\nu\dagger}_{i}(\bp,t)-B^{\bar{\nu}\dagger}_{i}(\bp,t)] \label{h_i},
\end{align}
where $N_{i}^{\nu}(\bp,t)=a_{i}^{\dagger}(\bp,t)a_{i}(\bp,t)$ and $B_{i}^{\nu}(\bp,t)=a_{i}(\bp,t)a_{i}(-\bp,t)$.
Because of the Majorana mass term, the lepton-number operator does not commute with the Hamiltonian. 
Consequently, the flavor-basis operators acquire nontrivial time dependence. 
In the absence of the Majorana mass term, the time evolution of the creation and annihilation operators is trivial, and each lepton number is separately conserved. 
To determine the time dependence of $L_\alpha(t)$ in the massive case, it is therefore necessary to express the flavor-basis operators at an initial time in terms of the mass eigenstate operators associated with the massive Majorana fields, whose time evolution is governed by definite energies $E_i(\bp)$.

Following the three-flavor formulation of \cite{SalimAdam:2021suq}, one finds that the flavor annihilation and creation operators at different times are related through a Bogoliubov transformation. 
Accordingly, a state with definite lepton number is no longer an energy eigenstate. 
In particular, the vacuum annihilated by the operators with definite lepton number, which we call the null-lepton-number vacuum, does not coincide with the ordinary mass-eigenstate vacuum, i.e. the lowest-energy vacuum. 
The relation between these two vacua is also described by a Bogoliubov transformation, as emphasized in~\cite{Morozumi:2022mqh}. 
This vacuum structure plays a central role in the time evolution of the operators and in the pair-creation processes discussed later.

\subsection{Time evolution of operators}
We now derive the time evolution of the flavor-basis operators. 
To this end, we express the flavor annihilation and creation operators in terms of the mass eigenstate operators associated with the massive Majorana fields. From Eqs.~\eqref{relation_Phi&nu}-\eqref{nuLa}, the relations are given by,
\begin{align}
    a_\alpha(\pm \bp,t) &= U_{\alpha i}\sqrt{\frac{E_i(\bp)+|\bp|}{2E_i(\bp)}}\left(a_{Mi}(\pm\bp,-)e^{-iE_i(\bp)t} \pm \frac{im_i}{E_i(\bp)+|\bp|}a_{Mi}^{\dagger}(\mp\bp,-)e^{iE_i(\bp)t} \right), \label{Mj and flavor}\\
    b_\alpha(\pm \bp,t) &= U_{\alpha i}^*
\sqrt{\frac{E_i(\bp)+|\bp|}{2E_i(\bp)}}
\left(a_{Mi}(\pm\bp,+)e^{-iE_i(\bp)t} \pm \frac{im_i}{E_i(\bp)+|\bp|}a_{Mi}^{\dagger}(\mp\bp,+)e^{iE_i(\bp)t} \right),
\end{align}
where the overall factor is changed according to the normalization of the operators adopted in this paper compared to those 
in \cite{Adam:2021qiq,SalimAdam:2021suq}.

Using the time evolution of the Majorana operators, one can derive the corresponding time evolution of the flavor-basis operators. 
The detailed derivation is presented in \cite{Adam:2021qiq,SalimAdam:2021suq} and will not be repeated here. 
Denoting the initial and final times by $t_0$ and $t$, respectively, the time evolution of the flavor-basis operators is given by
\begin{align}
a_{\alpha}( \pm \mathbf{p}, t)= & 
\sum_{\beta=e}^{\tau} \sum_{j=1}^3U_{\alpha j}\left[ U_{\beta j}^{*}
f_j(\bp,t-t_0)a_{\beta}( \pm \bp, t_{0}) \mp  U_{\beta j}g_j(\bp,t-t_0)a_{\beta}^{\dagger}(\mp \bp, t_{0})\right],\\
b_{\alpha}( \pm \mathbf{p}, t)
=& \sum_{\gamma=e}^{\tau} \sum_{j=1}^3U_{\alpha j}^{*}\left[ U_{\gamma j}f_j(\bp,t-t_0)b_{\gamma}( \pm \bp, t_{0}) \mp U_{\gamma j}^{*}g_j(\bp,t-t_0)b_{\gamma}^{\dagger}(\mp \bp, t_{0})\right],
\end{align}
where $f_j(\bp,t)=\cos E_{j}(\bp)t-i \frac{|\mathbf{p}|}{E_{j}(\bp)} \sin E_{j}(\bp)t$ and $g_j(\bp,t)=\frac{m_j}{E_{j}(\bp)} \sin E_{j}(\bp)t$. The time evolution of the mass-basis operators can likewise be obtained in the same way as for the flavor-basis operators, and is given by
\begin{align}
a_{j}( \pm \mathbf{p}, t)= & 
f_j(\bp,t-t_0)a_{j}( \pm \bp, t_{0}) \mp g_j(\bp,t-t_0)a_{j}^{\dagger}(\mp \bp, t_{0}), \label{teaj}\\
b_{j}( \pm \mathbf{p}, t)
=&  f_j(\bp,t-t_0)b_{j}( \pm \bp, t_{0}) \mp g_j(\bp,t-t_0)b_{j}^{\dagger}(\mp \bp, t_{0}).\label{tebj}
\end{align}

Following \cite{Morozumi:2025gmw}, we now introduce the pair operators in the three-flavor case by extending the corresponding definitions in the one-flavor case:
\begin{align}
    B_{ij}^{\nu}(\bp,t) &\equiv a_i(\bp,t)a_j(-\bp,t) ,\label{pairop}\\
    B_{\alpha\beta}^{\nu}(\bp,t) &\equiv a_\alpha(\bp,t)a_\beta(-\bp,t).
\end{align}
It should be noted that the pair operators are not symmetric under the exchange of \(i\) and \(j\), or of \(\alpha\) and \(\beta\); therefore, $B_{\alpha \beta}^\nu(\bp,t)\neq B_{\beta\alpha}^\nu(\bp,t)$ and $ B_{ij}^\nu(\bp,t)\neq B_{ji}^\nu(\bp,t)$.
We derive the pair operator time evolution from their commutation relations in the three-flavor case. 
Following \cite{Morozumi:2025gmw}, these relations are obtained by extending the corresponding one-flavor expressions to the three-flavor framework:
\begin{align}
    &\left[a_k(\bp,t),B_{ij}^{\nu\dagger}(\bp,t)\right]
    =-a_j^\dagger(-\bp,t)\delta_{ik} ,\quad 
    \left[a_k(-\bp,t),B_{ij}^{\nu\dagger}(\bp,t)\right]
    =a_i^\dagger(\bp,t)\delta_{kj},\\
    &\left[B_{mn}^\nu(\bp,t),B_{ij}^{\nu\dagger}(\bp,t)\right] 
    = \delta_{mi}\delta_{nj} - a_i^\dagger(\bp,t)a_m(\bp,t)\delta_{nj}
    -a_j^\dagger(-\bp,t)a_n(-\bp,t)\delta_{mi}.
\end{align}
With Eqs.~\eqref{teaj} and \eqref{pairop}, the time evolution of the pair operators is obtained as
\begin{align}
    B_{mn}^\nu(\bp,t) &= a_m(\bp,t)a_n(-\bp,t) ,\nn \\
    &= f_mf_nB_{mn}^\nu(\bp,t_0)
    -g_mg_nB_{nm}^{\nu\dagger}(\bp,t_0)
    +f_mg_n(\delta_{mn} 
    -a_{n}^{\dagger}(\bp, t_0)a_{m}(\bp, t_0)) \nn \\
    &-g_mf_na_{m}^{\dagger}(-\bp, t_0)a_{n}(-\bp, t_0),
\end{align}
where $f_m \equiv f_m(\bp,t-t_0)$ and $g_m\equiv g_m(\bp,t-t_0)$. We use this simplified notation in the following.
\subsection{Time evolution of the null lepton number vacuum}
Having established the time evolution of the relevant operators, we now derive the time evolution of the null lepton number vacuum. In our formulation, the vacuum is defined not by the mass eigenstate operator, but by the mass basis operator.
The eigenvalues of the lepton numbers $L_i(t)$ for the vacuum are zero.
Since the operators with momentum \(\bp \in A \) and \(-\bp \in \bar{A}\) are mixed by the Majorana mass term, it is convenient to express the Hilbert space in terms of direct product of the states labeled by momentum \(\bp \in A\).
The state is constructed from the vacuum defined in each momentum sector.
Accordingly, for each fixed momentum \(\bp\), we define the null lepton number vacuum in the momentum sector by
\begin{align}
    \ket{\tilde{0},t}_{\bp}=\ket{(0,0,0),t}_{\bp}.
\end{align}
The label \((0,0,0)\) denotes the null lepton number vacuum with respect to the mass-basis annihilation operators \(a_{i}(\pm\bp,t)\) and \(b_{i}(\pm\bp,t)\), with \(i=1,2,3\). Therefore, \(\ket{\tilde{0},t}_{\bp}\) is the state in the \(\bp\) sector for which all three lepton numbers $L_i(t)$ defined in the mass basis are zero.
Although the null lepton number vacuum is constructed using the mass-basis fields, it is annihilated by the annihilation operators in both the mass and flavor bases. The same also holds for the corresponding antiparticle annihilation operators. Explicitly,
\begin{align}
    a_{i}(\pm\bp,t)\ket{\tilde{0},t}_\bp = 0 , \quad b_{i}(\pm\bp,t)\ket{\tilde{0},t}_\bp = 0 ,
\end{align}
\begin{align}
    a_{\alpha}(\pm\bp,t)\ket{\tilde{0},t}_\bp = \sum_{i=1}^3 U_{\alpha i}a_{i}(\pm\bp,t)\ket{\tilde{0},t}_\bp = 0, \quad b_{\alpha}(\pm\bp,t)\ket{\tilde{0},t}_\bp = \sum_{i=1}^3 U_{\alpha i}^*b_{i}(\pm\bp,t)\ket{\tilde{0},t}_\bp = 0. \label{aket0}
\end{align}

From \eqref{aket0}, the lepton numbers defined with flavor basis $L_\alpha(t)$ also vanish.
The full null lepton number vacuum is formally constructed as the direct product over all momentum sectors,
\begin{align}
    \ket{\tilde{0},t}_{\mathrm{full}}=\prod_{\bp\in A}\ket{\tilde{0},t}_{\bp}.
\end{align}
This decomposition is useful because the total Hamiltonian $H$ can also be decomposed into the sector Hamiltonians $h_i(\bp)$, which acts on the Hilbert space of the momentum sector labeled by \(\bp \in A\), as shown in Eqs.\eqref{eq:Hamiltonian}-\eqref{h_i}.
Consequently, the vacuum structure can be analyzed independently in each sector.  
Following \cite{Morozumi:2025gmw}, we derive the time evolution of the null lepton number vacuum by using the Bogoliubov transformation and the time evolution of the operators in \eqref{teaj}, to obtain
\begin{align}
    \ket{\tilde{0},t}_\bp &=  \exp{i\sum_{i=1}^3h_i(\bp)(t-t_0)}\ket{\tilde{0},t_0}_\bp \nn \\
    &= \sum_{a,b,c=1}^3G^1_{a1}(\bp,t)G^2_{b1}(\bp,t)G^3_{c1}(\bp,t) \ket{\left(2(a-1),2(b-1),2(c-1)\right),t_0}_\bp \label{A-vacuum},
\end{align}
where the state on the left-hand side of Eq.~\eqref{A-vacuum} is expanded by a linear combination of \(3^3=27\) independent basis states, $\{ \ket{\left(2(a-1),2(b-1),2(c-1)\right),t_0}_\bp:a,b,c=1,2,3\}$.
Here, $h_i(\bp)$ is the Hamiltonian for each mass-basis field $i=1,2,3$. The numbers \(2(a-1)\), \(2(b-1)\), and \(2(c-1)\) denote the particle numbers associated with the mass-basis fields \(i=1,2,3\), respectively. 
For example, the index \(a\) specifies the component associated with the mass basis field (\(i=1\)): \(a=1\) corresponds to the vacuum component, \(a=2\) to the two-particle component, and \(a=3\) to the four-particle component.
The indices \(b\) and \(c\) are defined analogously for \(i=2\) and \(i=3\), respectively.
The first and second subscripts of $G^i_{rs}(\bp,t)$ label the initial and final particle-number states, respectively. Since the final state in Eq. \eqref{A-vacuum} is the null lepton-number vacuum, the second subscript $s$ is fixed to 1.
The corresponding functions $G^i_{11}(\bp,t),G^i_{21}(\bp,t)$, and $G^i_{31}(\bp,t) $ are given by
\begin{align}
     G^i_{11}(\bp,t) &=e^{2i|\bp|(t-t_0)}f_i^2 ,\label{G11}\\
     G^i_{21}(\bp,t) 
     &= -\sqrt{2}e^{2i|\bp|(t-t_0)}f_ig_i , \label{G21}\\
     G^i_{31}(\bp,t) &=  e^{2i|\bp|(t-t_0)}g_i^2 \label{G31}.
\end{align}
They form the first column of matrix $G^i(\bp,t)$,
\begin{align}
   G^i(\bp,t) = e^{2i|\bp|(t-t_0)}
    \begin{pmatrix}
    f_i^2 & \sqrt{2}f_ig_i & g_i^2 \\
    -\sqrt{2}f_ig_i & 1-2g_i^2 & \sqrt{2}f_i^*g_i \\
    g_i^2 & -\sqrt{2}f_i^*g_i & f_i^{*2}
    \end{pmatrix}.
\end{align}    
This expression is a direct three-flavor extension of the one-flavor result \cite{Morozumi:2025gmw}.   
The two-particle component $(a,b,$ or $c=2)$ describes the superposition of a neutrino pair with lepton number $+2$ and an antineutrino pair with lepton number $-2$. Each pair consists of (anti)neutrinos with opposite momenta.
The four-particle component $(a,b,$ or $c=3)$ corresponds to the state containing both a neutrino pair and an antineutrino pair. 
These multi-particle components originate from the fact that the null lepton-number vacuum is not an eigenstate of the Hamiltonian in the presence of the Majorana mass term. 

We now extend the vacuum evolution in Eq.~\eqref{A-vacuum} to particle-number eigenstates.
A state with definite particle numbers is obtained by acting the corresponding creation operators on the null lepton-number vacuum.
Therefore, its time evolution follows directly from Eq.~\eqref{A-vacuum} and is written as 
\begin{align}
    \ket{\left(2(l-1),2(m-1),2(n-1)\right),t}_\bp = \sum_{a,b,c=1}^3G^1_{al}G^2_{bm}G^3_{cn} \ket{\left(2(a-1),2(b-1),2(c-1)\right),t_0}_\bp \label{timeevo-state}
\end{align}
where $l,m,n=1 \sim 3$ and $G^1_{al}G^2_{bm}G^3_{cn}=G^1_{al}(\bp,t)G^2_{bm}(\bp,t)G^3_{cn}(\bp,t)$.
Furthermore, in the nonrelativistic regime, the null lepton number vacuum exhibits the nontrivial time evolution shown in Eq.~\eqref{A-vacuum}. By contrast, in the ultra-relativistic limit, the effect of the Majorana mass term becomes negligible, so that $g_i(\bp,t) \to 0$ and its time evolution becomes trivial.
To evaluate the transition probabilities associated with this nontrivial time evolution, it is useful to consider the momentum sectors separately.

In the one-flavor case \cite{Morozumi:2025gmw}, the momentum sector, referred to as the $\bq$-sector, is defined as the subspace spanned by the vacuum and the multi-particle states constructed from creation operators with momenta $\bq$ and $-\bq$. 
When the momentum of the initial neutrino is fixed to $\bp$, the corresponding sector is referred to as the $\bp$-sector, while the remaining momentum sectors are labeled by $\bq \neq \bp$.
This decomposition can also be applied to the three-flavor case. 
We now demonstrate that, within each momentum sector, the sum of the transition probabilities from the initial null lepton-number vacuum to all possible final states is equal to unity. Using the time evolution of the null lepton-number vacuum given in Eq. (\ref{timeevo-state}), we obtain
\begin{align}
    &\sum_{l,m,n=1}^3\left|{}_\bq\bra{\tilde{0},t_0}\ket{\left(2(l-1),2(m-1),2(n-1)\right),t}_\bq\right|^2 \nn \\
    = &\sum_{l,m,n=1}^3\sum_{a,b,c=1}^3|G^1_{al}|^2|G^2_{bm}|^2|G^3_{cn}|^2\left|{}_\bq\bra{\tilde{0},t_0}\ket{\left(2(a-1),2(b-1),2(c-1)\right),t_0}_\bq\right|^2 \nn \\
    =&\sum_{l,m,n=1}^3|G^1_{1l}|^2|G^2_{1m}|^2|G^3_{1n}|^2 = 1.
\end{align}
In deriving this result, we have used the relation $|f_i|^2+g_i^2=1$ and Eqs.\eqref{G11}-\eqref{G31}.
This result confirms that the sum of the transition probabilities from the null lepton-number vacuum to all possible final states is equal to unity in each momentum sector, even in the three-flavor case. Since the time evolution of different momentum sectors is independent, the contributions from all sectors other than the fixed \(\mathbf{p}\)-sector sum to unity when all their possible final states are included. Consequently, the transition probabilities associated with the initial neutrino of momentum \(\mathbf{p}\) can be evaluated entirely within the \(\mathbf{p}\)-sector. Hereafter, we focus on this sector and, for notational simplicity, write \(|\tilde{0},t\rangle_{\mathbf{p}}\) simply as \(|\tilde{0},t\rangle\), unless otherwise stated.
\section{Probabilities and Unitarity Relations}\label{sec:Probability}
In this section, we extend the oscillation probabilities and the unitarity relations for the one-flavor Majorana neutrinos \cite{Morozumi:2025gmw} to the three-flavor framework. 
In the one-flavor scenario, when a neutrino propagates at an energy scale where corrections of order $(m/E)^2$ cannot be neglected, an antineutrino pair is produced from the vacuum defined with respect to the lepton number. This process leads to lepton-number violation. 
When the framework is generalized to three flavors, the oscillation probabilities must be derived by taking into account all possible neutrino and antineutrino pair production processes while respecting the Pauli exclusion principle \cite{Pauli:1925nmn}. 

If the initial state is fixed to be an electron neutrino $\nu_e$ in the regime where $(m/E)^2$ is non-negligible, one finds that 45 neutrino- or antineutrino-pair creation channels are possible. This number follows from the combinatorics of the three neutrino flavors including all allowed neutrino and antineutrino pair configurations consistent with the Pauli exclusion principle. 
As the energy approaches to the rest mass, an even larger number of pair-creation channels must be taken into account.
In the present work, we therefore focus on the energy regime in which $(m/E)^2$ remains non-negligible and $(m/E)^{2n} (n\ge 2)$ can be ignored.
Under this approximation, we derive the oscillation probabilities together with the corresponding unitarity relations.

We first derive the flavor oscillation probabilities in the three-flavor framework in the absence of pair creation i.e. (\(a,b,c=1\)). 
We set the initial times as $t_0 = 0$. For the initial vacuum state $\ket{\tilde{0},t_0}=\ket{\tilde{0},0}$, we use the simplified notation $\ket{\tilde{0}}$ hereafter.
From Eq.(\ref{A-vacuum}), the transition amplitude for the process $\nu_\alpha(\bp) \to \nu_\beta(\bp)$ is given by,
\begin{align}
\mathcal{A}_{\nu_\alpha(\bp) \to \nu_\beta(\bp)}(\bp,t)=&\bra{\tilde{0},t}a_\beta(\bp,t)a^\dagger_\alpha(\bp,0)\ket{\tilde{0}}, \nn\\
=&\sum_{i,j=1}^3 U_{\beta j}U^*_{\alpha i} \bra{\tilde{0},t}a_j(\bp,t)a^\dagger_i(\bp,0)\ket{\tilde{0}}, \nn \\
=& e^{-6i|\bp|t}(f_1^{*}f_2^{*}f_3^{*})^2\sum_{i=1}^3\frac{U_{\beta i}U^*_{\alpha i}}{f_i^*} \label{A1to1}.
\end{align}
The transition probability for $\nu_\alpha(\bp) \to \nu_\beta(\bp)$ is given by,
\begin{align}
    P_{\nu_\alpha(\bp) \to \nu_\beta(\bp)}(\bp,t)=& |\mathcal{A}_{\nu_\alpha(\bp) \to \nu_\beta(\bp)}(\bp,t)|^2,\nn\\
    =& |f_1f_2f_3|^4\sum_{i,j=1}^3\left(\frac{U_{\beta i}U^*_{\alpha i}}{f_i^*}\right)\left(\frac{U^*_{\beta j}U_{\alpha j}}{f_j}\right).\label{P1to1}
\end{align}
In the ultra-relativistic limit, the oscillation probability obtained here leads to the conventional flavor oscillation probability. 
In this limit, the unitarity relation is also satisfied when summing over $\beta$. 
However, at energy scales where $(m/E)^2$ cannot be neglected, the unitarity relation is violated since the sum of the probabilities is not identically equal to 1, 
\begin{align}
   \sum_{\beta=e}^\tau P_{\nu_\alpha(\bp) \to \nu_\beta(\bp)}(\bp,t)&= \sum_{\beta=e}^\tau|f_1f_2f_3|^4\sum_{i,j=1}^3\left(\frac{U_{\beta i}U^*_{\alpha i}}{f_i^*}\right)\left(\frac{U^*_{\beta j}U_{\alpha j}}{f_j}\right), \nn \\
   &=\prod_{k=1}^3|1-g_k^2|^2\sum_{i=1}^3\frac{|U_{\alpha i}|^2}{1-g_i^2} \le \sum_{i=1}^3|U_{\alpha i}|^2 =1. \label{UnitP1to1}
\end{align}
The equality in Eq.~\eqref{UnitP1to1} holds at the initial time ($t=0$) when \(g_k=0\) for all \(k\).  Between the initial time ($t=0$) and the shortest period of periodic functions \(g_k (k=1 \sim 3)\), all \(g_k\) are nonzero. 
Then the right-hand side is strictly smaller than unity. 
Therefore, the unitarity relation is manifestly violated when only the ordinary one-particle flavor states are summed. 
The missing probability is accounted for by transitions to additional multi-particle states, namely neutrino or antineutrino pair states.
In the one-flavor case, the violation of the unitarity relation arises solely from the production of antineutrino pairs, in accordance with the Pauli exclusion principle. 
When the framework is extended to three flavors, however, one must take into account not only antineutrino pairs but also neutrino pairs whose flavors differ from the final flavor of the oscillating neutrino. 
As a result, two types of processes occur $\nu_\alpha(\bp) \to \nu_\beta(\bp)\bar{\nu}_\gamma(\bp)\bar{\nu}_\delta(-\bp)$ and $\nu_\alpha(\bp) \to \nu_\beta(\bp)\nu_\gamma(\bp)\nu_\delta(-\bp)$. 
The latter process occurs for the case $\beta \neq \gamma
$.
Furthermore, in the regime where the subleading contribution of order $(m/E)^2$ cannot be neglected, only the two processes described above need to be considered. 
However, if the neutrino energy is further reduced, contributions of order $(m/E)^4$ also become relevant, leading to the production of more than one pair and consequently increasing the number of possible combinations. 
Such $(m/E)^4$ contributions become significant only in the regime $E \sim m$, where experimental observation is expected to be extremely challenging. 
For this reason, in the present work we restrict our analysis of the oscillation probabilities to processes up to order $(m/E)^2$.
The approximation up to this order is applied after deriving the exact results for the processes $\nu_\alpha(\bp) \to \nu_\beta(\bp)\bar{\nu}_\gamma(\bp)\bar{\nu}_\delta(-\bp)$, $\nu_\alpha(\bp) \to \nu_\beta(\bp)\nu_\gamma(\bp)\nu_\delta(-\bp)$ and $\nu_\alpha(\bp) \to \nu_\beta(\bp)$, i.e.,
Eq.(\ref{P1to1}).
We now derive the transition amplitudes for the processes responsible for the violation of the unitarity relation.

The process $\nu_\alpha(\bp) \to \nu_\beta(\bp)\bar{\nu}_\gamma(\bp)\bar{\nu}_\delta(-\bp)$ corresponds to the production of an antineutrino pair that accompanies the oscillating neutrino. 
The transition amplitude for this process is given by,
\begin{align}
     \mathcal{A}_{\nu_\alpha(\bp) \to \nu_\beta(\bp)\bar{\nu}_\gamma(\bp)\bar{\nu}_\delta(-\bp)}(\bp,t)
=&\bra{\tilde{0},t}B_{\gamma\delta}^{\bar{\nu}}(\bp,t)a_\beta(\bp,t)a^\dagger_\alpha(\bp,0)\ket{\tilde{0}}, \nn \\
=&\sum_{m,n,i,j}U^*_{\gamma m}U^*_{\delta n}U_{\beta j} U^*_{\alpha i}\bra{\tilde{0},t}B_{mn}^{\bar{\nu}}(\bp,t_f)a_j(\bp,t)a^\dagger_i(\bp,0)\ket{\tilde{0}}, \nn \\
=& (f_1^*f_2^*f_3^*)^2e^{-6i|\bp|t}\sum_{n,j=1}^3\left(\frac{U^*_{\gamma n}g_nU^*_{\delta n}}{f_n^*}\right)\left(\frac{U_{\beta j} U^*_{\alpha j}}{f_j^*}\right).\label{Aapair}
\end{align}

The process $\nu_\alpha(\bp) \to \nu_\beta(\bp)\nu_\gamma(\bp)\nu_\delta(-\bp)$ corresponds to the production of a neutrino pair whose flavor differs from the final flavor of the oscillating neutrino. 
The corresponding transition amplitude is given by,
\begin{align}
   \mathcal{A}_{\nu_\alpha(\bp) \to \nu_\beta(\bp)\nu_\gamma(\bp)\nu_\delta(-\bp)}(\bp,t)
=&\bra{\tilde{0},t}B_{\gamma\delta}^{\nu}(\bp,t)a_\beta(\bp,t)a^\dagger_\alpha(\bp,0)\ket{\tilde{0}}, \nn \\
    =&\sum_{m,n,i,j}U_{\gamma m}U_{\delta n}U_{\beta j} U^*_{\alpha i}\bra{\tilde{0},t}B_{mn}^{\nu}(\bp,t)a_j(\bp,t)a^\dagger_i(\bp,0)\ket{\tilde{0}}, \nn \\
    =& e^{-6i|\bp|t} (f_1^*f_2^*f_3^*)^2\sum_{n\neq j}\left(\frac{U_{\gamma n}g_nU_{\delta n}}{f_n^*}\frac{U_{\beta j}U^*_{\alpha j}}{f_j^*}-\frac{U_{\beta n}g_nU_{\delta n}}{f_n^*}\frac{U_{\gamma j}U^*_{\alpha j}}{f_j^*}\right).\label{Apair}
\end{align}

Having obtained the transition amplitudes for processes $\nu_\alpha(\bp) \to \nu_\beta(\bp)\bar{\nu}_\gamma(\bp)\bar{\nu}_\delta(-\bp)$ and $\nu_\alpha(\bp) \to \nu_\beta(\bp)\nu_\gamma(\bp)\nu_\delta(-\bp)$, we evaluate the corresponding transition probabilities up to order $(m/E)^2$. The exact transition probabilities for these processes are given by
\begin{align}
    P_{\nu_\alpha(\bp) \to \nu_\beta(\bp)\bar{\nu}_\gamma(\bp)\bar{\nu}_\delta(-\bp)}(\bp,t) &= \left|\mathcal{A}_{\nu_\alpha(\bp) \to \nu_\beta(\bp)\bar{\nu}_\gamma(\bp)\bar{\nu}_\delta(-\bp)}(\bp,t)\right|^2, \nn\\
    &= |f_1f_2f_3|^4 \sum_{n,j=1}^3\sum_{n',j'=1}^3\left(\frac{U^*_{\gamma n}g_nU^*_{\delta n}}{f_n^*}\right)\left(\frac{U_{\beta j} U^*_{\alpha j}}{f_j^*}\right) \nn \\
    &\times\left(\frac{U_{\gamma n'}g_{n'}U_{\delta n'}}{f_{n'}}\right)\left(\frac{U^*_{\beta j'} U_{\alpha j'}}{f_{j'}}\right), \label{Papair} \\
    P_{\nu_\alpha(\bp) \to \nu_\beta(\bp)\nu_\gamma(\bp)\nu_\delta(-\bp)}(\bp,t) &= \left|\mathcal{A}_{\nu_\alpha(\bp) \to \nu_\beta(\bp)\nu_\gamma(\bp)\nu_\delta(-\bp)}(\bp,t) \right|^2, \nn \\
    &= |f_1f_2f_3|^4\sum_{n\neq j}\left(\frac{U_{\gamma n}g_nU_{\delta n}}{f_n^*}\frac{U_{\beta j}U^*_{\alpha j}}{f_j^*}-\frac{U_{\beta n}g_nU_{\delta n}}{f_n^*}\frac{U_{\gamma j}U^*_{\alpha j}}{f_j^*}\right)\nn \\
    &\times\sum_{n'\neq j'}\left(\frac{U^*_{\gamma n'}g_{n'}U^*_{\delta n'}}{f_{n'}}\frac{U^*_{\beta j'}U_{\alpha j'}}{f_{j'}}-\frac{U^*_{\beta n'}g_{n'}U^*_{\delta n'}}{f_{n'}}\frac{U^*_{\gamma j'}U_{\alpha j'}}{f_{j'}}\right).\label{Ppair}
\end{align}
Expanding the exact transition probabilities in powers of $m/E$ and retaining terms up to order $(m/E)^2$, we obtain
\begin{align}
    P_{\nu_\alpha(\bp) \to \nu_\beta(\bp)}(\bp,t)
    &\simeq (1-2\sum_{k=1}^3g_k^2)\sum_{i,j=1}^3\left(\frac{U_{\beta i}U^*_{\alpha i}}{f_i^*}\right)\left(\frac{U^*_{\beta j}U_{\alpha j}}{f_j}\right), \\
    P_{\nu_\alpha(\bp) \to \nu_\beta(\bp)\bar{\nu}_\gamma(\bp)\bar{\nu}_\delta(-\bp)}(\bp,t)
    &\simeq \left(\sum_{n=1}^3U^*_{\gamma n}g_ne^{-iE_nt}U^*_{\delta n}\right)\left(\sum_{j=1}^3U_{\beta j}e^{-iE_jt} U^*_{\alpha j}\right) \nn \\
    &\times \left(\sum_{n'=1}^3U_{\gamma n'}g_{n'}e^{iE_{n'}t}U_{\delta n'}\right)\left(\sum_{j'=1}^3U^*_{\beta j'}e^{iE_{j'}t} U_{\alpha j'}\right), \label{P13} \\
    P_{\nu_\alpha(\bp) \to \nu_\beta(\bp)\nu_\gamma(\bp)\nu_\delta(-\bp)}(\bp,t)  
    &\simeq \sum_{n\neq j}\sum_{n'\neq j'}e^{-i(E_n+E_j-E_{n'}-E_{j'})t}g_ng_{n'}U_{\delta n}U^*_{\alpha j}U^*_{\delta n'}U_{\alpha j'} \nn \\
    &\times\left(U_{\gamma n}U_{\beta j}-U_{\beta n}U_{\gamma j}\right)
    \left(U^*_{\gamma n'}U^*_{\beta j'}-U^*_{\beta n'}U^*_{\gamma j'}\right)
   .
\end{align}
Having obtained the oscillation probabilities including subleading corrections up to order $(m/E)^2$, we now examine whether these three probabilities satisfy the unitarity relation. 
First, for the process $\nu_\alpha(\bp) \to \nu_\beta(\bp)$, summing over all final states gives,
\begin{align}
    \sum_{\beta=e}^{\tau}P_{\nu_\alpha(\bp) \to \nu_\beta(\bp)}(\bp,t) &= \sum_{\beta=e}^{\tau}(1-2\sum_{k=1}^3g_k^2)\sum_{i,j=1}^3\left(\frac{U_{\beta i}U^*_{\alpha i}}{f_i^*}\right)\left(\frac{U^*_{\beta j}U_{\alpha j}}{f_j}\right), \nn \\
    &\simeq 1-\sum_{j=1}^3\left|U_{\alpha j}\right|^2(\sum_{k} g_k^2 +\sum_{k\neq j}g_k^2).  \label{Psum}
\end{align}
Similarly, summing all final states for processes $\nu_\alpha(\bp) \to \nu_\beta(\bp)\bar{\nu}_\gamma(\bp)\bar{\nu}_\delta(-\bp)$ and $\nu_\alpha(\bp) \to \nu_\beta(\bp)\nu_\gamma(\bp)\nu_\delta(-\bp)$, we obtain the following.
\begin{align}
    \sum_{\beta,\gamma,\delta}P_{\nu_\alpha(\bp) \to \nu_\beta(\bp)\bar{\nu}_\gamma(\bp)\bar{\nu}_\delta(-\bp)}(\bp,t)
    &\simeq  \sum_{j=1}^3\left|U_{\alpha j}\right|^2 \sum_{k} g_k^2, \label{Papairsum}\\
   \sum_{\delta} \sum_{\beta < \gamma}P_{\nu_\alpha(\bp) \to \nu_\beta(\bp)\nu_\gamma(\bp)\nu_\delta(-\bp)}(\bp,t) 
    &\simeq \sum_{j=1}^3 \left|U_{\alpha j}\right|^2\sum_{k\neq j}g_k^2,\label{Ppairsum}
\end{align}
where we introduce the flavor ordering $e <\mu <\tau$ for the summation symbol, $\sum_{\beta < \gamma}$.
Adding Eqs.~(\ref{Psum}), (\ref{Papairsum}), and (\ref{Ppairsum}), we obtain,
\begin{align}    
\sum_{\beta}P_{\nu_\alpha(\bp) \to \nu_\beta(\bp)}(\bp,t)+ \sum_{\beta,\gamma,\delta}P_{\nu_\alpha(\bp) \to \nu_\beta(\bp)\bar{\nu}_\gamma(\bp)\bar{\nu}_\delta(-\bp)}(\bp,t)+\sum_{\delta} \sum_{\beta < \gamma} P_{\nu_\alpha(\bp) \to \nu_\beta(\bp)\nu_\gamma(\bp)\nu_\delta(-\bp)}(\bp,t)= 1.
\end{align}
Therefore, the unitarity relation is satisfied up to $(\frac{m}{E})^2$ including the subleading contributions.
Furthermore, we note the probability for the transition to the three neutrino with $L=3$ is  smaller than that for the transition to a neutrino and a anti-neutrino pair with $L=-1$ ,
\begin{align}    
\sum_{\beta,\gamma,\delta} P_{\nu_\alpha(\bp) \to \nu_\beta(\bp)\bar{\nu}_\gamma(\bp)\bar{\nu}_\delta(-\bp)}(\bp,t)-
\sum_{\delta} \sum_{\beta < \gamma} P_{\nu_\alpha(\bp) \to \nu_\beta(\bp){\nu}_\gamma(\bp){\nu}_\delta(-\bp)}(\bp,t)
\simeq\sum_{j=1}^3 \left|U_{\alpha j}\right|^2g_j^2 \ge 0.
\end{align}
Using the expression above, one can estimate the expectation value of the total lepton number $L(t) = \sum_\alpha L_\alpha(t)$ with the accuracy up to the order of $(\frac{m}{E})^2$.
\begin{align}
    \bra{\nu_\alpha}L(t)\ket{\nu_\alpha} &= \sum_\beta P_{\nu_\alpha(\bp) \to \nu_\beta(\bp)}(\bp,t)  - \sum_{\beta,\gamma,\delta} P_{\nu_\alpha(\bp) \to \nu_\beta(\bp)\bar{\nu}_\gamma(\bp)\bar{\nu}_\delta(-\bp)}(\bp,t)  \nn \\
    &+ 3\sum_{\delta} \sum_{\beta < \gamma} P_{\nu_\alpha(\bp) \to \nu_\beta(\bp){\nu}_\gamma(\bp){\nu}_\delta(-\bp)}(\bp,t) \nn \\
    &= \sum_{j=1}^3\left|U_{\alpha j}\right|^2 \left(1- 2\frac{m_j^2}{E_j(\bp)^2}\sin^2 E_j(\bp)t  \right). \label{tLnumber}
\end{align}
The result is consistent with one flavor case \cite{Morozumi:2025gmw}. 
One also finds it agrees with the exact result of the total lepton number for three flavor case \cite{Adam:2021qiq}.
\begin{figure}[htbp]
    \centering
    \includegraphics[width=0.8\linewidth]{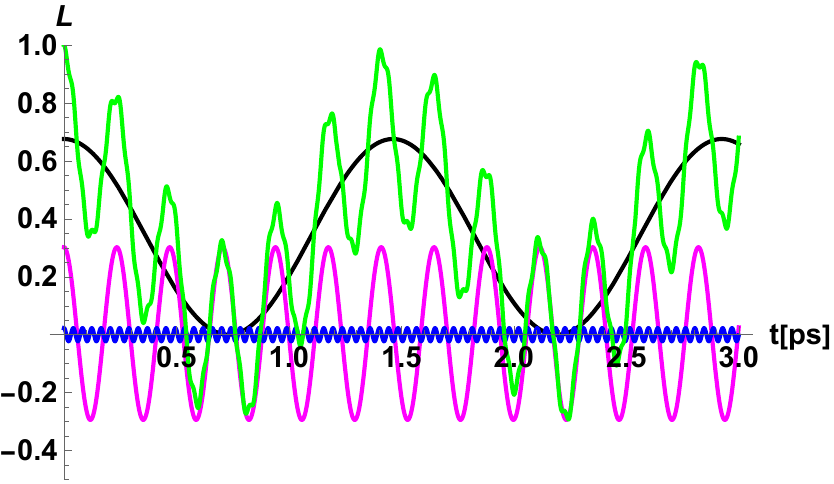}
    \caption{The expectation value for the total lepton number $\bra{\nu_e}L(t)\ket{\nu_e}$. The momentum $|\bp|=m_{lightest}=0.001(\mathrm{eV})$. The green line corresponds to the total lepton number and the black line shows the lightest mass contribution ($j=1$).  The pink colored line and the blue line correspond to $j=2$ and $j=3$ contribution, respectively.}
    \label{fig:total lepton number}
\end{figure}
\\
In Fig.\Ref{fig:total lepton number}, the expectation value in Eq.\eqref{tLnumber} is shown for $\alpha =e$ and normal hierarchical case. Three mass eigenstates contributions are also shown.
Each mass eigenstate contribution is proportional to $|U_{ej}|^2 (j=1,2,3)$ multiplied by the time dependent factor $ 1-2(\frac{m_j}{E_j} \sin E_j t)^2$. 
With the choice of the momentum $|\bp|=m_{lightest}$, $j=2$ and $j=3$ mass eigenstates are non-relativistic as the contribution oscillates as $\pm |U_{ej}|^2$ $(j=2,3)$, while the lightest mass contribution oscillates as $|U_{e1}|^2 (\cos E_1t)^2$.
The  oscillation periods are determined by $\frac{\pi}{E_j}$. The lightest mass eigenstate has the longest period as shown by the black line and the heaviest one has the shortest period as shown by the blue line.
\section{CP-odd Observables}\label{sec:Majorana Phase}
We now turn to the CP properties of the multi-particle transition probabilities obtained in Sec.~\ref{sec:Probability}.
The oscillation probability for a relativistic neutrino in vacuum does not depend on the Majorana phases contained in the lepton mixing matrix.
However, in the present quantum-field-theoretic formulation, the Majorana mass term gives rise to pair creation from the null lepton-number vacuum, and the flavor state evolves into a superposition including multi-particle components.
As a result, the transition probabilities to such states contain interference terms which depend on Majorana phases of the mixing matrix.
We demonstrate that these terms can generate Majorana-phase-dependent CP asymmetries of the order $(m/E)^2$.
We compare the transition probabilities from a neutrino to the multi-particle state with those of the CP-conjugate processes. For this purpose, we first clarify the CP transformation of the flavor-basis operators.
These operators appear in the expansion of the left-handed neutrino field with a definite flavor.
Using the convention summarized in Appendix \ref{sec:appendix CP transformation}, their CP transformation is given by 
\begin{align}
    CPa_\alpha(\pm\bp,t)(CP)^{-1} &= \pm ib_\alpha(\mp\bp,t) , \label{CPoperator_a} \\
    CPb_\alpha^{\dagger}(\pm\bp,t)(CP)^{-1} &= \pm ia_\alpha^\dagger(\mp\bp,t). \label{CPoperator_b}
\end{align}
Therefore, the CP-conjugate process for $\nu_\alpha(\bp) \to \nu_\beta(\bp)\bar{\nu}_\gamma(\bp)\bar{\nu}_\delta(-\bp)$ is $\bar{\nu}_\alpha(-\bp) \to \bar{\nu}_\beta(-\bp)\nu_\gamma(-\bp)\nu_\delta(\bp)$. Accordingly, the CP-conjugate probability is given by
\begin{align}
 P[\bar{\nu}_\alpha(-\bp) \to \bar{\nu}_\beta(-\bp)\nu_\gamma(-\bp)\nu_\delta(\bp)]  
  &\simeq \left(\sum_nU_{\gamma n}e^{-iE_n t}U_{\delta n}g_n\right)\left(\sum_jU^*_{\beta j}e^{-iE_j t}U_{\alpha j}\right) \nn \\
  &\times\left(\sum_{n'}U^*_{\gamma n'}e^{iE_{n'} t}U^*_{\delta n'}g_{n'}\right)\left(\sum_{j'}U_{\beta j'}e^{iE_{j'} t}U^*_{\alpha j'}\right) \label{P13CP}.
\end{align}
We now derive the time-dependent CP asymmetry for the transition probabilities Eq.(\ref{P13}) and Eq.(\ref{P13CP}).
The corresponding CP asymmetry $A_{\bar{\nu}\bar{\nu}}^{CP}(\bp,t)$ is given by,
\begin{align}
    A_{\bar{\nu}\bar{\nu}}^{CP}(\bp,t) =& P[\nu_\alpha(\bp) \to \nu_\beta(\bp)\bar{\nu}_\gamma(\bp)\bar{\nu}_\delta(-\bp)]-P[\bar{\nu}_\alpha(-\bp) \to \bar{\nu}_\beta(-\bp)\nu_\gamma(-\bp)\nu_\delta(\bp)] \nn \\
    =& \left|\sum_nU^*_{\gamma n}e^{-iE_nt}U^*_{\delta n}g_n\right|^2\left|\sum_jU_{\beta j}e^{-iE_jt}U^*_{\alpha j}\right|^2
    - \left|\sum_nU_{\gamma n}e^{-iE_nt}U_{\delta n}g_n\right|^2\left|\sum_jU^*_{\beta j}e^{-iE_jt}U_{\alpha j}\right|^2  \nn \\
    =& -2\sum_{n,n'}\sum_{j,j'}R_n^{\gamma\delta}(t)R_{n'}^{\gamma\delta}(t)K_j^{\beta\alpha}K_{j'}^{\beta\alpha}\Big[
    \cos(\Delta E_{nn'}t)\cos2(\Phi_n^{\gamma\delta}-\Phi_{n'}^{\gamma\delta})\sin(\Delta E_{jj'}t)\sin(\alpha_j^{\beta\alpha}-\alpha_{j'}^{\beta\alpha}) \nn \\
    +&\sin (\Delta E_{nn'}t) \sin 2(\Phi_n^{\gamma\delta}-\Phi_{n'}^{\gamma\delta})\cos(\Delta E_{jj'}t)\cos(\alpha_j^{\beta\alpha}-\alpha_{j'}^{\beta\alpha})\Big] \label{deltaPanp},
\end{align}
where $\Delta E_{nn'} =  E_{n}(\bp)- E_{n'}(\bp) ,\quad\Delta E_{jj'}= E_{j}(\bp)- E_{j'}(\bp)$.
For clarity, we give explicit expressions for the quantities appearing in Eq.~\eqref{deltaPanp}.
Using Eq.~\eqref{PMNS}, they are written as
\begin{align}
  R_n^{\gamma\delta}(t) = g_n(t)\sqrt{(\mathrm{Re}(V_{\gamma n}V_{\delta n}))^2+(\mathrm{Im}(V_{\gamma n}V_{\delta n}))^2}&,\quad 2\Phi_n^{\gamma\delta} = 2\phi_n + \arg(V_{\gamma n}V_{\delta n}), \label{RandPhi} \\
  K_j^{\beta\alpha} = \sqrt{(\mathrm{Re}(V^*_{\beta j}V_{\alpha j}))^2+(\mathrm{Im}(V^*_{\beta j}V_{\alpha j}))^2} &, \quad \alpha_j^{\beta\alpha} = \arg(V^*_{\beta j}V_{\alpha j}) \label{Kalpha}, 
\end{align}
where $\phi_n$ is Majorana phase and the matrix elements $V_{\alpha i}$ represents the CKM-like part of the PMNS matrix.
Next, we apply the same construction as in Eqs.~\eqref{deltaPanp}-\eqref{Kalpha} to the
channel in which the initial neutrino state evolves into a final state
containing a neutrino pair.
The resulting time-dependent CP asymmetry $A_{\nu\nu}^{CP}(\bp,t)$ is given by,
\begin{align}
   A_{\nu\nu}^{CP}(\bp,t)
    &= P[\nu_\alpha(\bp) \to \nu_\beta(\bp)\nu_\gamma(\bp)\nu_\delta(-\bp)] -  P[\bar{\nu}_\alpha(-\bp) \to \bar{\nu}_\beta(-\bp)\bar{\nu}_\gamma(-\bp)\bar{\nu}_\delta(\bp)] \nn \\
    &= 2\sum_{n,n'}\sum_{j,j'}R^{\gamma\delta}_n(t)R^{\gamma\delta}_{n'}(t)K^{\beta\alpha}_jK^{\beta\alpha}_{j'}\left[
    \sin(\Delta E_{nn'}t) \sin 2(\Phi_n^{\gamma\delta}-\Phi_{n'}^{\gamma\delta})\cos(\Delta E_{jj'}t)\cos(\alpha_j^{\beta\alpha}-\alpha_{j'}^{\beta\alpha}) \right.\nn \\
    & \left.-\cos(\Delta E_{nn'}t)\cos 2(\Phi_n^{\gamma\delta}-\Phi_{n'}^{\gamma\delta})\sin(\Delta E_{jj'}t)\sin(\alpha_j^{\beta\alpha}-\alpha_{j'}^{\beta\alpha})\right] \nn \\
    &+ 2\sum_{n,n'}\sum_{j,j'}R^{\beta\delta}_n(t)R^{\beta\delta}_{n'}(t)K^{\gamma\alpha}_jK^{\gamma\alpha}_{j'}\Big[
    \sin(\Delta E_{nn'}t)\sin2(\Phi_n^{\beta\delta}-\Phi_{n'}^{\beta\delta})\cos(\Delta E_{jj'}t)\cos(\alpha_j^{\gamma\alpha}-\alpha_{j'}^{\gamma\alpha}) \nn \\
    &-\cos (\Delta E_{nn'}t) \cos 2(\Phi_n^{\beta\delta}-\Phi_{n'}^{\beta\delta})\sin(\Delta E_{jj'}t)\sin(\alpha_j^{\gamma\alpha}-\alpha_{j'}^{\gamma\alpha})\Big] \nn \\
    &+
    4\sum_{n,n'}\sum_{j,j'}R_n^{\gamma\delta}(t)R_{n'}^{\beta\delta}(t)K_j^{\beta\alpha}K_{j'}^{\gamma\alpha}\sin (\Delta E_{nn'}+\Delta E_{jj'})t \nn \\
    &\times\left[\cos 2(\Phi_n^{\gamma\delta}-\Phi_{n'}^{\beta\delta})\sin(\alpha_j^{\beta\alpha}-\alpha_{j'}^{\gamma\alpha})-\sin2(\Phi_n^{\gamma\delta}-\Phi_{n'}^{\beta\delta})\cos(\alpha_j^{\beta\alpha}-\alpha_{j'}^{\gamma\alpha})\right]. \label{DeltaPnp}
\end{align}
The origin of the Majorana-phase dependence is transparent from the mixing-matrix elements of the pair-production amplitude.  
The ordinary oscillation probability is proportional to the following product of PMNS matrix elements, 
\begin{align}
    U_{\beta j}U_{\alpha j}^{*}
    =
    V_{\beta j}V_{\alpha j}^{*},
\end{align}
where the dependence on the Majorana phases cancels.
  In contrast, the antineutrino pair-production amplitude contains the factor
\begin{align}
    U_{\gamma n}^{*}U_{\delta n}^{*}
    =
    V_{\gamma n}^{*}V_{\delta n}^{*}e^{-2i\phi_n},
\end{align}
while the corresponding CP-conjugate amplitude contains the factor
\begin{align}
    U_{\gamma n}U_{\delta n}
    =
    V_{\gamma n}V_{\delta n}e^{2i\phi_n}.
\end{align}
Therefore, the interference terms between different mass eigenstates depends on the Majorana phase differences $\phi_n-\phi_{n'}$.
This shows that the CP asymmetries in Eqs.~\eqref{deltaPanp} and \eqref{DeltaPnp} contains Majorana-phase-dependent contributions, in contrast to the conventional vacuum oscillation probability.

We next present numerical results for the time-dependent CP asymmetries discussed above.
The purpose of this analysis is to demonstrate how the Majorana phases enter the CP asymmetries through the pair-production amplitudes and how they modify the time evolution of the asymmetries.
Using representative values of the neutrino parameters, we compare the results obtained by setting the Majorana phases to zero with those obtained for nonzero Majorana phases.
In the numerical analysis, we use the neutrino oscillation parameters given by the best fit parameters of NuFIT~6.1 \cite{NuFit}.
We take the lightest neutrino mass to be $m_{\rm lightest}=0.001\,{\rm eV}$ and choose the momentum as $|\bp|=0.1\,{\rm eV}$.
With this choice, the ratio \((m_i/E_i)^2\) is not negligibly small, especially for the heavier mass eigenstates.
Therefore, the pair-production contributions induced by the Majorana mass term can become visible in the time-dependent CP asymmetries.
This parameter choice is useful for illustrating the subleading effects that are absent in the conventional ultra-relativistic approximation.

\begin{figure}[htbp]
  \centering

  \renewcommand{\arraystretch}{1.1}
  \setlength{\tabcolsep}{3pt}
  \setlength{\extrarowheight}{2pt}

  \captionsetup[subfigure]{
    labelformat=parens,
    justification=centering,
    singlelinecheck=false,
    skip=2pt
  }

  \begin{tabular}{
    |>{\centering\arraybackslash}m{0.10\textwidth}
    |>{\centering\arraybackslash}m{0.42\textwidth}
    |>{\centering\arraybackslash}m{0.42\textwidth}|
  }
    \hline

    Neutrino pair
    &
    $(\alpha_{21},\alpha_{31})=(0,0)$
    &
    $(\alpha_{21},\alpha_{31})
    =\left(\dfrac{\pi}{2},-\dfrac{\pi}{2}\right)$
    \tabularnewline
    \hline

    $(\bar{\nu}_e,\bar{\nu}_e)$
    &
    \subcaptionbox{$\nu_e(\bp) \to \nu_\mu(\bp) \bar{\nu}_e(\bp)\bar{\nu}_e(-\bp)$
      \label{fig:pair-ee-zero}
    }[\linewidth]{
      \includegraphics[
        width=\linewidth,
        height=4.2cm,
        keepaspectratio
      ]{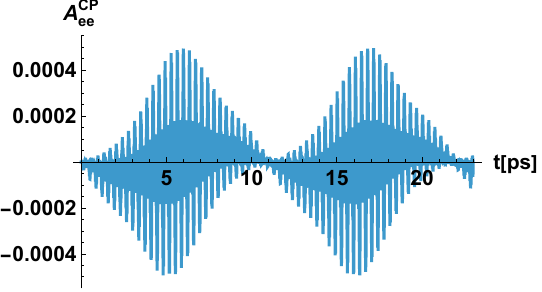}
    }
    &
    \subcaptionbox{$\nu_e(\bp) \to \nu_\mu (\bp)\bar{\nu}_e(\bp)\bar{\nu}_e(-\bp)$
      \label{fig:pair-ee-phase}
    }[\linewidth]{
      \includegraphics[
        width=\linewidth,
        height=4.2cm,
        keepaspectratio
      ]{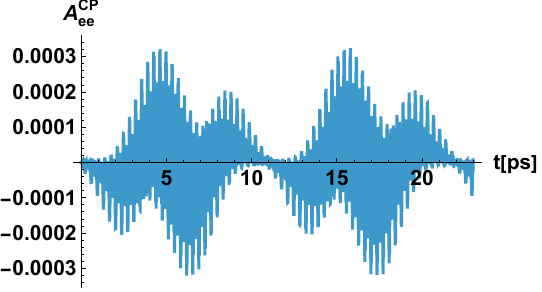}
    }
    \tabularnewline
    \hline

    $(\bar{\nu}_e,\bar{\nu}_\mu)$
    &
    \subcaptionbox{ $\nu_e(\bp) \to \nu_\mu (\bp)\bar{\nu}_e(\bp)\bar{\nu}_\mu(-\bp)$ 
      \label{fig:pair-emu-zero}
    }[\linewidth]{
      \includegraphics[
        width=\linewidth,
        height=4.2cm,
        keepaspectratio
      ]{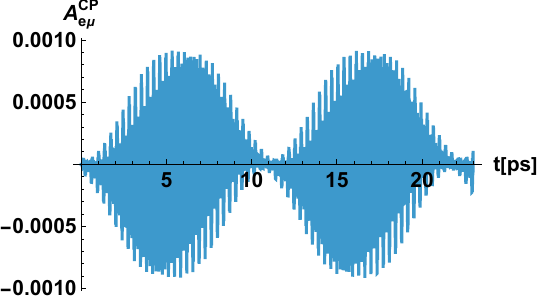}
    }
    &
    \subcaptionbox{ $\nu_e(\bp) \to \nu_\mu(\bp) \bar{\nu}_e(\bp)\bar{\nu}_\mu(-\bp)$ 
      \label{fig:pair-emu-phase}
    }[\linewidth]{
      \includegraphics[
        width=\linewidth,
        height=4.2cm,
        keepaspectratio
      ]{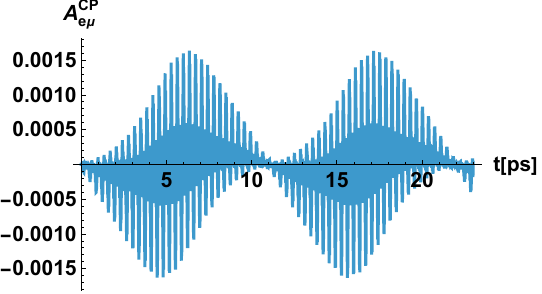}
    }
    \tabularnewline
    \hline

    $(\bar{\nu}_\mu,\bar{\nu}_\mu)$
    &
    \subcaptionbox{ $\nu_e(\bp) \to \nu_\mu(\bp) \bar{\nu}_\mu(\bp)\bar{\nu}_\mu(-\bp)$ 
      \label{fig:pair-mumu-zero}
    }[\linewidth]{
      \includegraphics[
        width=\linewidth,
        height=4.2cm,
        keepaspectratio
      ]{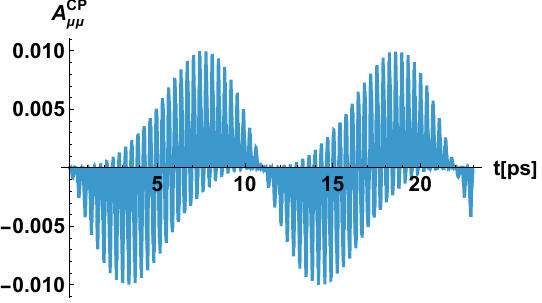}
    }
    &
    \subcaptionbox{ $\nu_e(\bp) \to \nu_\mu(\bp) \bar{\nu}_\mu(\bp)\bar{\nu}_\mu(-\bp)$ 
      \label{fig:pair-mumu-phase}
    }[\linewidth]{
      \includegraphics[
        width=\linewidth,
        height=4.2cm,
        keepaspectratio
      ]{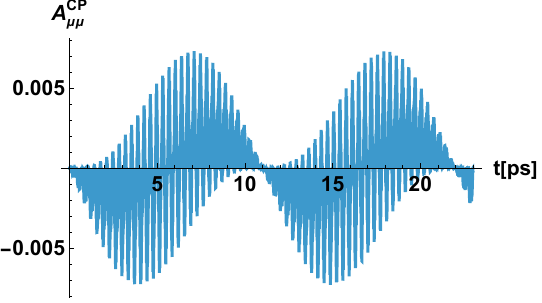}
    }
    \tabularnewline
    \hline

  \end{tabular}

  \caption{Time evolution of the CP asymmetry $A_{\bar{\nu}\bar{\nu}}^{CP}(\bp,t)$ for different antineutrino-pair flavor combinations and Majorana phases in the normal mass ordering. The Dirac CP phase is fixed at $\delta_{\mathrm{CP}}=212^\circ$ for all panels. The left and right columns correspond to the Majorana phases $(\alpha_{21},\alpha_{31})=(0,0)$ and $(\pi/2,-\pi/2)$, respectively. The upper, middle, and lower panels show the antineutrino-pair flavor combinations $(\bar{\nu}_e,\bar{\nu}_e)$, $(\bar{\nu}_e,\bar{\nu}_\mu)$, and $(\bar{\nu}_\mu,\bar{\nu}_\mu)$, respectively.}
  \label{fig:pair-phase-comparison}
\end{figure}

\begin{figure}
    \centering
    \includegraphics[width=1.0\linewidth]{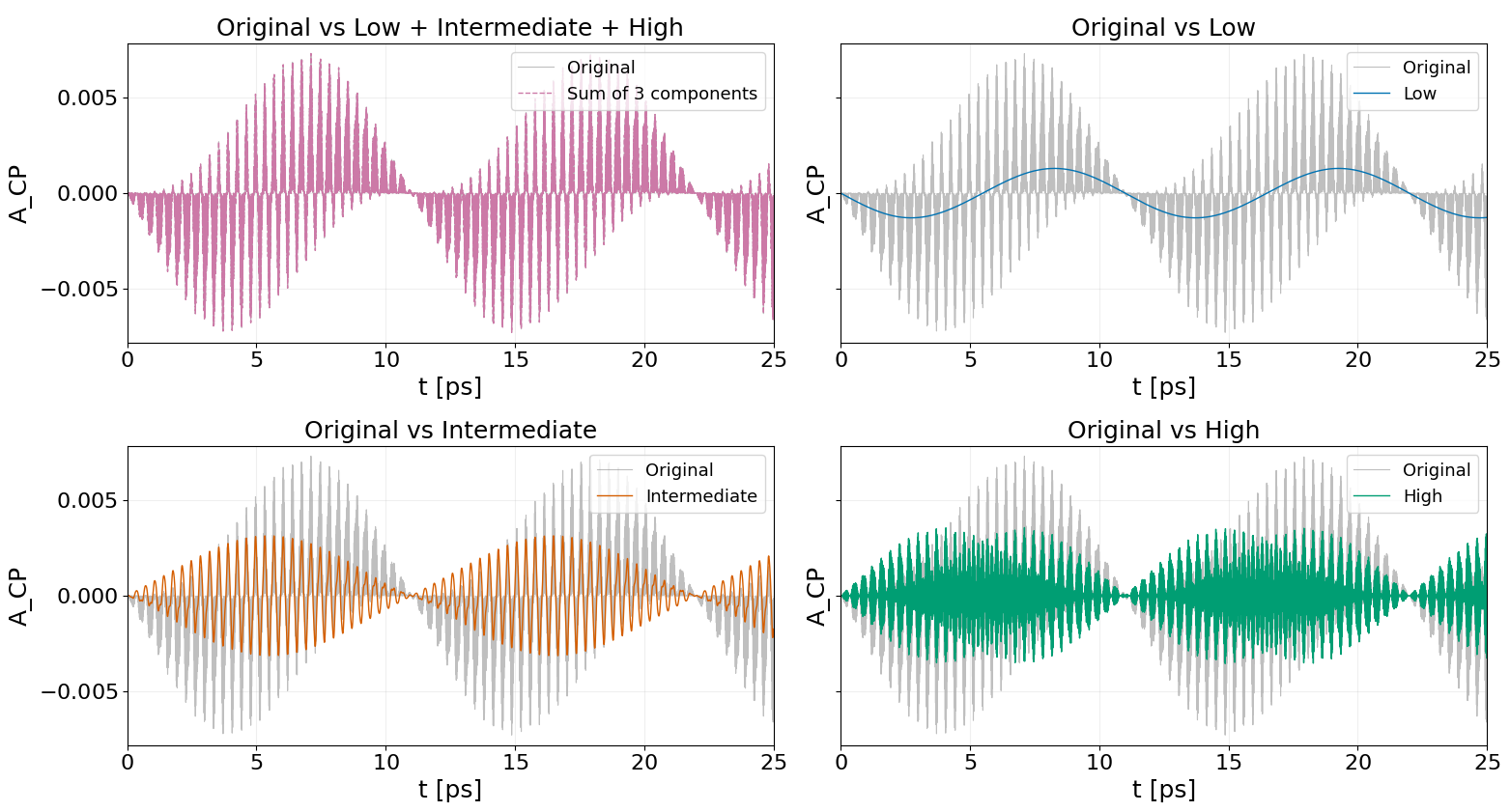}
    \caption{Time dependence of the CP asymmetry $A_{\bar{\nu}\bar{\nu}}^{CP}(\mathbf{p},t)$ for the flavor combination $(\alpha,\beta,\gamma,\delta)=(e,\mu,\mu,\mu)$. The original CP asymmetry (gray) is compared with the sum of the low, intermediate, and high frequency components (magenta, upper left), and with each component separately: low (blue, upper right), intermediate (orange, lower left), and high (green, lower right). The sum of the three components reproduces the original time dependence.}
    \label{fig:Slow+mid+Fast}
\end{figure}

\begin{figure}[htbp]
  \centering

  \renewcommand{\arraystretch}{1.1}
  \setlength{\tabcolsep}{3pt}
  \setlength{\extrarowheight}{2pt}

  \captionsetup[subfigure]{
    labelformat=parens,
    justification=centering,
    singlelinecheck=false,
    skip=2pt
  }

  \begin{tabular}{
    |>{\centering\arraybackslash}m{0.10\textwidth}
    |>{\centering\arraybackslash}m{0.42\textwidth}
    |>{\centering\arraybackslash}m{0.42\textwidth}|
  }
    \hline

    Neutrino pair
    &
    $(\alpha_{21},\alpha_{31})=(0,0)$
    &
    $(\alpha_{21},\alpha_{31})
    =\left(\dfrac{\pi}{2},-\dfrac{\pi}{2}\right)$
    \tabularnewline
    \hline

    $(\bar{\nu}_e,\bar{\nu}_e)$
    &
    \subcaptionbox{ $\nu_e(\bp) \to \nu_\mu (\bp)\bar{\nu}_e(\bp)\bar{\nu}_e(-\bp)$ 
      \label{fig:pair-ee-zero_IO}
    }[\linewidth]{
      \includegraphics[
        width=\linewidth,
        height=4.2cm,
        keepaspectratio
      ]{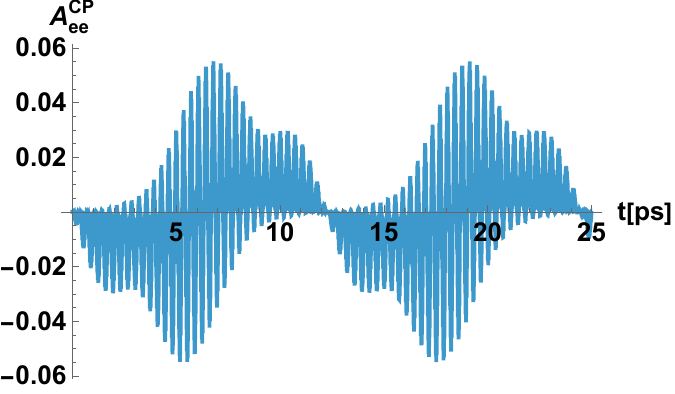}
    }
    &
    \subcaptionbox{ $\nu_e(\bp) \to \nu_\mu (\bp)\bar{\nu}_e(\bp)\bar{\nu}_e(-\bp)$ 
      \label{fig:pair-ee-phase_IO}
    }[\linewidth]{
      \includegraphics[
        width=\linewidth,
        height=4.2cm,
        keepaspectratio
      ]{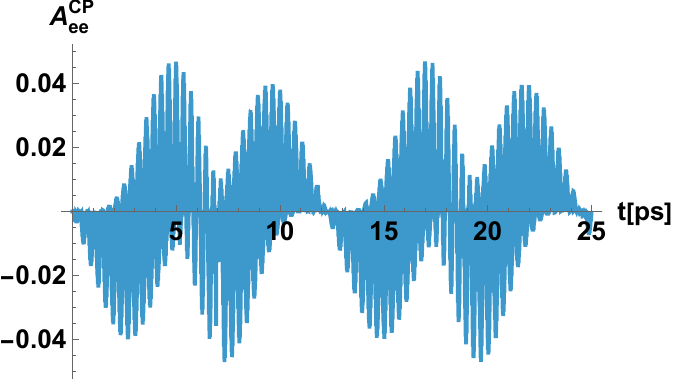}
    }
    \tabularnewline
    \hline

    $(\bar{\nu}_e,\bar{\nu}_\mu)$
    &
    \subcaptionbox{ $\nu_e(\bp) \to \nu_\mu (\bp)\bar{\nu}_e(\bp)\bar{\nu}_\mu(-\bp)$ 
      \label{fig:pair-emu-zero_IO}
    }[\linewidth]{
      \includegraphics[
        width=\linewidth,
        height=4.2cm,
        keepaspectratio
      ]{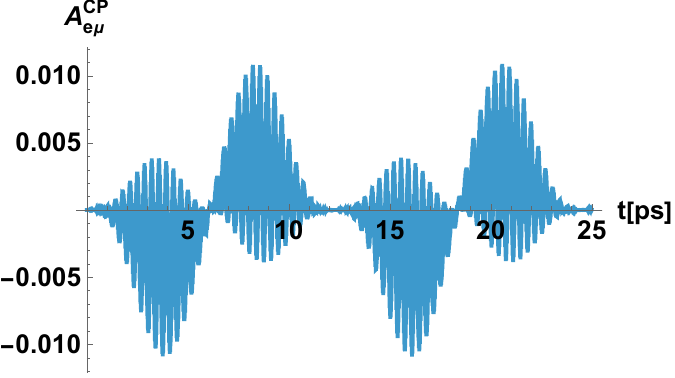}
    }
    &
    \subcaptionbox{ $\nu_e(\bp) \to \nu_\mu (\bp)\bar{\nu}_e(\bp)\bar{\nu}_\mu(-\bp)$ 
      \label{fig:pair-emu-phase_IO}
    }[\linewidth]{
      \includegraphics[
        width=\linewidth,
        height=4.2cm,
        keepaspectratio
      ]{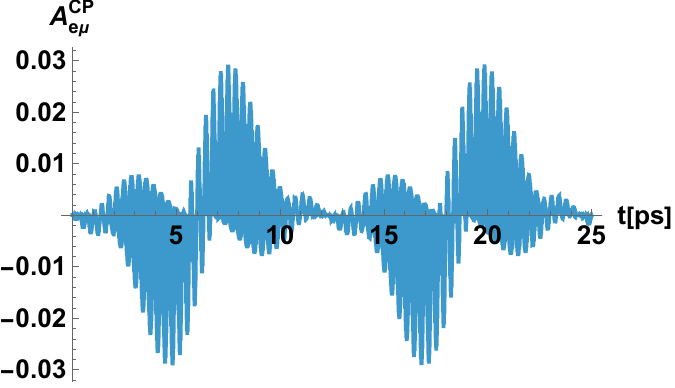}
    }
    \tabularnewline
    \hline

    $(\bar{\nu}_\mu,\bar{\nu}_\mu)$
    &
    \subcaptionbox{ $\nu_e(\bp) \to \nu_\mu (\bp)\bar{\nu}_\mu(\bp)\bar{\nu}_\mu(-\bp)$ 
      \label{fig:pair-mumu-zero_IO}
    }[\linewidth]{
      \includegraphics[
        width=\linewidth,
        height=4.2cm,
        keepaspectratio
      ]{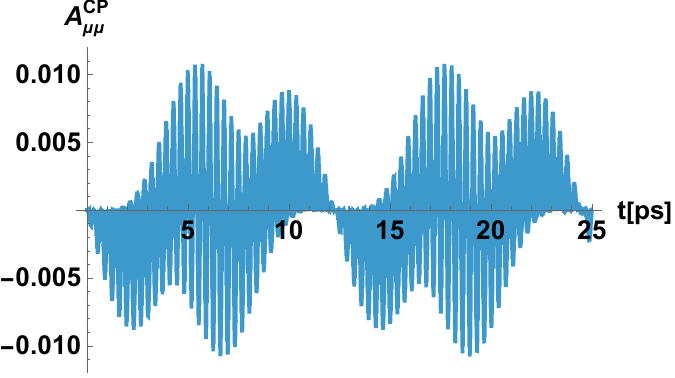}
    }
    &
    \subcaptionbox{ $\nu_e(\bp) \to \nu_\mu (\bp)\bar{\nu}_\mu(\bp)\bar{\nu}_\mu(-\bp)$ 
      \label{fig:pair-mumu-phase_IO}
    }[\linewidth]{
      \includegraphics[
        width=\linewidth,
        height=4.2cm,
        keepaspectratio
      ]{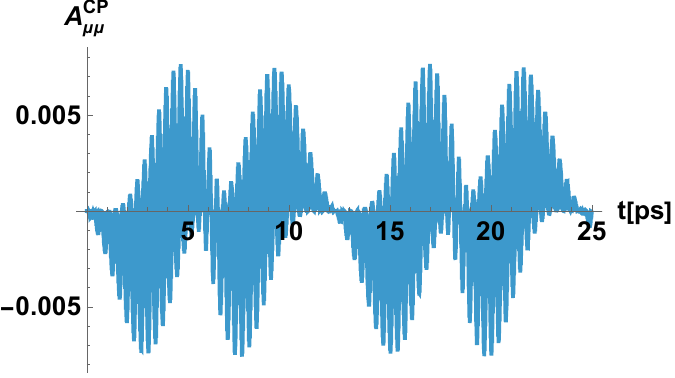}
    }
    \tabularnewline
    \hline

  \end{tabular}

  \caption{Same as Fig.~\ref{fig:pair-phase-comparison}, but for the inverted mass ordering with the Dirac CP phase fixed at $\delta_{\mathrm{CP}}=274^\circ$.}
  \label{fig:pair-phase-comparison_IO}
\end{figure}

In the following analysis, we focus on $A_{\bar{\nu}\bar{\nu}}^{CP}(\bp,t)$.
This choice is useful because the effect of the Majorana phases, as well as its dependence on the neutrino mass ordering, can be seen more transparently in the time-dependent behavior.
For $A_{\nu\nu}^{CP}(\bp,t)$, the corresponding probabilities contain several interference terms, and the resulting time dependence exhibits a more complicated oscillatory structure.
Therefore, in this subsection, we restrict the time-dependent comparison to $A_{\bar{\nu}\bar{\nu}}^{CP}(\bp,t)$. To make its time-dependent contributions more explicit, we rewrite the expression as follows:
\begin{align}
    A_{\bar{\nu}\bar{\nu}}^{CP}(\bp,t) =& \frac{1}{2}\sum_{n,n',j,j'}\mathrm{Im}\left(X_n^*X_{n'}Y_j^*Y_{j'} \right)\frac{m_nm_{n'}}{E_n(\bp)E_{n'}(\bp)} \nn \\
    \times & \left[\sin {(2\Delta E_{nn'
    }+\Delta E_{jj'})t} + \sin{\Delta E_{jj'}t} + \sin {(2E_{n'
    }(\bp)-\Delta E_{jj'})t} - \sin {(2E_{n
    }(\bp)+\Delta E_{jj'})t}\right],
\end{align}
where $X_n = U_{\gamma n}U_{\delta n}$ and $Y_j = U^*_{\beta j}U_{\alpha j}$.
In the plots shown below, $A_{\bar{\nu}\bar{\nu}}^{CP}(\bp,t)$ is evaluated for the process in which an initial electron neutrino changes into a muon neutrino, accompanied by the production of an antineutrino pair, and for the corresponding CP-conjugate process. 
Figures \ref{fig:pair-phase-comparison} ,\ref{fig:Slow+mid+Fast}, and \ref{fig:pair-phase-comparison_IO} show the time evolution of $A_{\bar{\nu}\bar{\nu}}^{CP}(\bp,t)$ for representative flavor combinations of the final-state pair.
In each plot, the result obtained without Majorana phases is compared with that obtained for nonzero Majorana phases.
This comparison illustrates how the Majorana phases modify the oscillatory behavior of $A_{\bar{\nu}\bar{\nu}}^{CP}(\bp,t)$. 

We first discuss the normal ordering. 
Figures~\eqref{fig:pair-ee-zero}-\eqref{fig:pair-mumu-phase} show $A_{\bar{\nu}\bar{\nu}}^{CP}(\bp,t)$ for three representative flavor combinations of the final-state antineutrino pair. The left panels correspond to vanishing Majorana phases, while the right panels show the results with nonzero Majorana phases. 
The Dirac CP phase is fixed at $\delta_{\mathrm{CP}}=212^\circ$ throughout. 
As shown in the figures, both the amplitude and time dependence of the CP asymmetry depend on the final-state flavor combination and the Majorana phases. 
In particular, varying the Majorana phases modifies not only the oscillation amplitudes but also the shapes of their amplitude modulation.

The oscillatory behavior exhibits three characteristic frequency ranges, which can be understood from the energy eigenvalues $E_i=\sqrt{|\bp|^2+m_i^2}$. 
The time dependence of pair-production amplitudes involving $g_n(t)=(m_n/E_n)\sin(E_nt)$, together with interference among different mass eigenstates, shows energy differences, their harmonics and combination frequencies. We classify these frequencies into three ranges: low-frequency ($0<\omega<0.002\,\mathrm{eV}$), intermediate-frequency ($0.002\leq\omega<0.05\,\mathrm{eV}$), and high-frequency ($\omega\geq0.05\,\mathrm{eV}$). 
The low-frequency component mainly contains $\omega = E_2-E_1$ and its second and third harmonics, whereas the intermediate component includes $\omega = E_3-E_1$, $\omega = E_3-E_2$, and their combination frequencies. The high component contains frequencies around $\omega = 2E_n$ and related combination frequencies.

Figure~\ref{fig:Slow+mid+Fast} compares the individual frequency components with the original CP asymmetry for $(\alpha,\beta,\gamma,\delta)=(e,\mu,\mu,\mu)$. 
In general, oscillatory contributions with sufficiently small amplitudes relative to other components become less visible in the resulting waveform. 
For example, although the low component contains the fundamental frequency $E_2-E_1$ and its higher harmonics, the fundamental contribution dominates for this flavor combination, resulting in an approximately sinusoidal oscillation. 
The intermediate component exhibits pronounced amplitude modulation, while the high component contributes to short-period oscillatory structures. 
The sum of these three components reproduces the original CP asymmetry.
Furthermore, the difference between two nearby intermediate frequencies, $E_3-E_1$ and $E_3-E_2$, equals $E_2-E_1$. 
Their interference can therefore generate a beat structure characterized by the same energy difference as the low-frequency component. 
Similar interference between nearby frequencies also occurs in the high-frequency component and can produce amplitude modulation on the same long time scale. 
For example, the frequency difference between $2E_n+\Delta E_{21}$ and $2E_n$ is also $\Delta E_{21}$. 
The corresponding envelope recurrence period is approximately $11\,\mathrm{ps}$. However, both the intermediate and high components contain multiple frequencies, so their actual amplitude modulation depends on the interference among several oscillatory contributions and their relative coefficients. 

The Majorana phases modify the coefficients of the oscillatory components through the mixing matrix without changing their frequencies. 
This changes the interference patterns among different frequency components, giving rise to the differences in time dependence observed in Fig.~\ref{fig:pair-phase-comparison}. 
Even when both Majorana phases vanish, the CP asymmetry generally remains nonzero due to the non-vanishing Dirac CP phase.
\newpage
Next, we compare these results with those for the inverted ordering (IO). 
Figures~\eqref{fig:pair-ee-zero_IO}-\eqref{fig:pair-mumu-phase_IO} show the corresponding CP asymmetry $A_{\bar{\nu}\bar{\nu}}^{CP}(\bp,t)$ for the same final-state flavor combinations, with the Dirac CP phase fixed at $\delta_{\mathrm{CP}}=274^\circ$. 
As in normal ordering, oscillatory behavior can be characterized by low-, intermediate-, and high-frequency components, although their frequencies and relative amplitudes differ. 
The magnitude and time dependence of the CP asymmetry also depend on the flavor combination and the Majorana phases. 
The differences in the oscillation patterns between the two mass orderings reflect changes in the neutrino mass spectrum and mixing parameters.
We have also examined the case of a vanishing Dirac CP phase, and when both Majorana phases are set to $(\alpha_{21},\alpha_{31})=(0,0)$, the CP asymmetry vanishes, as expected. 
This provides a consistency check of the CP-asymmetry formula in the CP-conserving limit.

The comparison between the normal and inverted orderings shows that the magnitude and oscillatory behavior of the CP asymmetry depend on the neutrino mass spectrum and mixing parameters. 
In particular, the effects of the Majorana phases differ between the two orderings, modifying the amplitudes of the oscillatory components and their interference patterns. 
As discussed above, the characteristic frequencies are determined by combinations of the neutrino energies, whereas the Majorana phases enter through the coefficients of these components.

This ordering dependence is closely related to the effective Majorana mass matrix elements that enter the pair-production amplitudes in Eqs. \eqref{Aapair} and \eqref{Apair}. 
For a fixed lightest neutrino mass, the relative contributions of the mass eigenstates differ between the two orderings. 
In the normal ordering, the contribution from the heaviest mass eigenstate can be suppressed in channels involving electron flavor because of the small mixing element $U_{e3}$. 
In contrast, the two heavier mass eigenstates in the inverted ordering have sizable electron-flavor components. 
Consequently, the relative contributions of different mass eigenstates to the pair-production amplitudes can change significantly between the two orderings. 
However, the magnitude of the CP asymmetry is not determined solely by the effective Majorana mass matrix elements, but also by interference among the oscillatory contributions.

More generally, the CP asymmetries associated with pair production contain Majorana-phase-dependent contributions arising from combinations of mixing matrix elements that do not appear in conventional single-particle oscillation probabilities. 
The numerical results demonstrate that their time-dependent behavior depends on the flavor combination, the Majorana phases, and the neutrino mass ordering. 
In particular, the different oscillatory patterns can be understood in terms of the relative amplitudes and interference of the frequency components identified above.

These Majorana-phase-dependent effects originate from the multi-particle components induced by the Majorana mass term. 
Since the pair-production contributions are proportional to factors of $m_n/E_n$, their effects are suppressed in the relativistic limit $m_n\ll |\bp|$. 
Thus, the corresponding contributions become negligible in this limit, recovering the conventional oscillation behavior to leading order. 
The CP asymmetries studied here therefore characterize additional field-theoretic effects associated with Majorana neutrinos, beyond the conventional single-particle description.
\section{Conclusion}\label{sec:Conclusion}
In this paper, we have extended the quantum-field-theoretic treatment of Majorana neutrino oscillations to the three-flavor case and derived the corresponding oscillation formulas.  
This extension provides a natural generalization of the one-flavor framework and allows us to investigate flavor mixing and the effects of the Majorana mass term within a unified formulation.  
In particular, it incorporates subleading contributions beyond the conventional ultra-relativistic approximation.

A characteristic feature of the three-flavor case is the emergence of multi-particle transition channels associated with neutrino-pair or antineutrino-pair production induced by the Majorana mass term.  
These channels arise from the nontrivial time evolution of the null lepton number vacuum. 
We have shown that, if only the ordinary one-particle flavor states are summed over, the unitarity relation is not satisfied at generic times.  
The missing probability is recovered once the additional multi-particle states are included.  
Thus, the three-flavor framework clarifies how the field-theoretic vacuum structure modifies the conventional oscillation picture at subleading order.

We have also analyzed CP-conjugate processes involving the multi-particle final states.  In contrast to the conventional single-particle vacuum oscillation probability, the pair-production amplitudes contain mixing-matrix combinations such as $U_{\gamma n}^{*}U_{\delta n}^{*}$ and $U_{\gamma n}U_{\delta n}$.  
These factors allow the interference terms to depend on Majorana phase differences.  
Consequently, the corresponding CP asymmetries can exhibit Majorana-phase-dependent contributions in addition to those associated with the Dirac CP phase. 
This provides a possible way to characterize Majorana mass effects within the three-flavor oscillation framework.

Our numerical analysis reveals that these CP asymmetries exhibit nontrivial oscillatory structures that depend on the flavor combination, the Majorana phases, and the neutrino mass ordering. 
By decomposing the analytic expression into low-, intermediate-, and high-frequency components, we have shown that the original time dependence is reproduced by their superposition. 
The resulting oscillation patterns are governed by the relative amplitudes of the frequency components and interference among nearby frequencies, which can generate characteristic amplitude modulations. 
The Majorana phases modify these coefficients without changing the underlying frequencies.

The comparison between the normal and inverted mass orderings further illustrates the role of the neutrino mass spectrum. 
The effective Majorana mass matrix provides a qualitative understanding of the ordering dependence of the pair-production amplitudes. 
However, the magnitude and time dependence of the resulting CP asymmetry are determined not only by the relative contributions of the mass eigenstates but also by their mixing parameters and the interference among the oscillatory terms. 
Thus, the effective Majorana mass matrix alone does not determine the full behavior of the CP asymmetry.

The Majorana-phase-dependent effects found in this work are tied to the multi-particle components induced by the Majorana mass term.  
Since these contributions involve the functions $g_i(t)=(m_i/E_i)\sin(E_i t)$, they are suppressed in the ultra-relativistic limit $m_i/E_i\to 0$.  
In this limit, the conventional result that Majorana phases do not affect vacuum flavor oscillation probabilities is recovered.  
Therefore, the CP-odd observables studied here should be regarded as subleading low-energy effects arising from the field-theoretic treatment of Majorana neutrino oscillations.

The present analysis is a step toward a more complete understanding of Majorana neutrino oscillations in regimes where subleading mass effects are not negligible.  
It would be interesting to investigate how the CP-odd observables derived here may be connected to phenomenological situations and whether they can provide experimentally relevant signatures of Majorana mass effects.  

\begin{appendices} 
\renewcommand{\thesection}{\Alph{section}}
\counterwithin*{equation}{section}
\renewcommand\theequation{\thesection\arabic{equation}}
\section{CP transformation of neutrino-field operators}
\label{sec:appendix CP transformation}
In this appendix, we summarize the CP transformation properties of the operators appearing in the neutrino field. These relations are used in Sec. \ref{sec:Majorana Phase} to derive the CP-conjugate transition amplitudes and the corresponding CP asymmetries.
We consider the CP transformation in the flavor basis. 
The left-handed neutrino field is expanded in terms of the creation and annihilation operators labeled by their flavor  $ (\alpha=e,\mu,\tau)$. 
Under CP transformation, these operators are related to the corresponding antiparticle operators with reversed momentum. 
In the following, we derive the transformation rules explicitly and then apply them to the time-dependent operators used in the main text.
The left-handed flavor neutrino field $\nu_{L\alpha}(t,\bx)$ can be written in terms of the chiral field $\eta_{\alpha}^{\nu}(t,\bx)$ as
\begin{align}
  \nu_{L\alpha}(t,\bx) = \begin{pmatrix}0 \\ \eta_{\alpha}^{\nu}(t,\bx)\end{pmatrix}.
\end{align}
From the plane-wave expansion of $\nu_{L\alpha}(t,\bx)$ in Eq.~(\ref{nuLa}), the chiral field $\eta_\alpha^{\nu}(t,\bx)$ is expressed as
\begin{align}
  \eta^\nu_{\alpha}(t,\bx) 
  =& \sum_{\bp \neq 0}\frac{1}{\sqrt{\Omega}}\left(a_\alpha(\bp,t)\phi_{-}(\bn)e^{i\bp\cdot \bx}-b_\alpha^{\dagger}(\bp,t)\phi_{-}(\bn)e^{-i\bp\cdot \bx} \right). \label{eta}
\end{align}
Using Eqs.~(\ref{phi_n})-(\ref{Iphi_pm}), Eq.~(\ref{eta}) can be rewritten as
\begin{align}
    \eta^\nu_{\alpha}(t,\bx) 
    =& \sum_{\bp \in A}\frac{1}{\sqrt{\Omega}} \left[\left(a_\alpha(\bp,t)\phi_{-}(\bn)+ib_\alpha^{\dagger}(-\bp,t)\phi_{+}(\bn) \right)e^{i\bp\cdot \bx}\right. \nn \\
    &\left.-\left(ia_\alpha(-\bp,t)\phi_{+}(\bn)+b_\alpha^{\dagger}(\bp,t)\phi_{-}(\bn) \right)e^{-i\bp\cdot \bx}\right].
\end{align}
The antineutrino chiral field $\eta^{\bar{\nu}}_{\alpha}(\bx,t)$ can then be expressed in terms of the neutrino chiral field as
\begin{align}
  \eta^{\bar{\nu}}_{\alpha}(t,\bx) 
  = CP\eta^\nu_{\alpha}(t,-\bx)(CP)^{-1} 
  = -i\sigma^2\eta^{\nu*}_{\alpha}(t,\bx), \label{antieta}
\end{align}
where $CP$ is the operator that implements the CP transformation which acts on the operator at $t$, and $\sigma^2$ denotes the second Pauli matrix.
To derive the CP transformation rules for the individual operators, we expand the two expressions in Eq.~\eqref{antieta} explicitly. The transformation of each creation and annihilation operator is then obtained by comparing the coefficients of the corresponding plane-wave modes.
We first evaluate the CP-transformed field $CP\eta^\nu_{\alpha}(t,-\bx)(CP)^{-1}$,
\begin{align}
  CP\eta^\nu_{\alpha}(t,-\bx)(CP)^{-1} 
  =&\sum_{\bp \in A}\frac{1}{\sqrt{\Omega}} \left[\left(CPa_\alpha(\bp,t)(CP)^{-1}\phi_{-}(\bn)+iCPb_\alpha^{\dagger}(-\bp,t)(CP)^{-1}\phi_{+}(\bn) \right)e^{-i\bp\cdot \bx}\right. \nn \\
  &\left.-\left(iCPa_\alpha(-\bp,t)(CP)^{-1}\phi_{+}(\bn)+CPb_\alpha^{\dagger}(\bp,t)(CP)^{-1}\phi_{-}(\bn) \right)e^{i\bp\cdot \bx}\right]. \label{etaCP}  
\end{align}
We then evaluate the expression obtained from the complex conjugate of the neutrino chiral field $ -i\sigma^2\eta^{\nu*}_{\alpha}(t,\bx)$,
\begin{align}
  -i\sigma^2\eta^{\nu*}_{\alpha}(t,\bx)  
  =& \sum_{\bp \in A}\frac{1}{\sqrt{\Omega}}\left[\left(a_\alpha^\dagger(\bp,t)(-i\sigma^2\phi^*_{-}(\bn))-ib_\alpha(-\bp,t)(-i\sigma^2\phi^*_{+}(\bn)) \right)e^{-i\bp\cdot \bx}\right. \nn \\
  &\left.-\left(-ia_\alpha^\dagger(-\bp,t)(-i\sigma^2\phi^*_{+}(\bn))+b_\alpha(\bp,t)(-i\sigma^2\phi^*_{-}(\bn)) \right)e^{i\bp\cdot \bx}\right] \nn \\
  =& \sum_{\bp \in A}\frac{1}{\sqrt{\Omega}} \left[\left(a_\alpha^\dagger(\bp,t)\phi_{+}(\bn)+ib_\alpha(-\bp,t)\phi_{-}(\bn) \right)e^{-i\bp\cdot \bx}\right. \nn \\
  &\left.-\left(ia_\alpha^\dagger(-\bp,t)\phi_{-}(\bn)+b_\alpha(\bp,t)\phi_{+}(\bn)\right)e^{i\bp\cdot \bx}\right]. \label{isigma}
\end{align}
Comparing the coefficients of the corresponding plane-wave modes in Eqs.~(\ref{etaCP}) and (\ref{isigma}), we obtain the transformation rules for the creation and annihilation operators as
\begin{align}
    CPa_\alpha(\pm\bp,t)(CP)^{-1} &= \pm ib_\alpha(\mp\bp,t), \\
    CPb_\alpha^{\dagger}(\pm\bp,t)(CP)^{-1} &= \pm ia_\alpha^\dagger(\mp\bp,t).
\end{align}
Thus, Eqs.~(\ref{CPoperator_a}) and (\ref{CPoperator_b}) are obtained.
\section{Rotational invariance of transition probabilities
} \label{sec:Rotational Symmetry}
In this appendix, we summarize the rotational transformation properties relevant for relating the operators with momenta $\bp$ and $-\bp$.
We consider a rotation by $\pi$ that changes the direction of the momentum,
\begin{align}
    \bp \longrightarrow -\bp .
\end{align}
The corresponding unitary rotation operator is denoted by
$\mathcal{R}_{\pi}$.
Specifically, one can choose the momentum $\bp$ to $+z$ direction without loss of generality.
In this case, for a spin-$1/2$ field, a rotation by $\pi$ about the $y$-axis perpendicular to $\bp$ gives
\begin{align}
    D(R_{\pi})=-i\sigma^2 ,
\end{align}
where $D(R)$ denotes the spin-$1/2$ representation matrix associated with the spatial rotation $R$.
Using the relations for the helicity spinors in Eqs.~(\ref{phi_n}) and (\ref{phi_pm}), one obtains
\begin{align}
    \mathcal{R}_{\pi}
    a_i(\bp,t)
    \mathcal{R}_{\pi}^{-1}
    &=
    a_i(-\bp,t),
    \\
    \mathcal{R}_{\pi}
    a_i(-\bp,t)
    \mathcal{R}_{\pi}^{-1}
    &=
    -a_i(\bp,t),
    \label{eq:rotation-a}
\end{align}
and similarly,
\begin{align}
    \mathcal{R}_{\pi}
    b_i(\bp,t)
    \mathcal{R}_{\pi}^{-1}
    &=
    b_i(-\bp,t),
    \\
    \mathcal{R}_{\pi}
    b_i(-\bp,t)
    \mathcal{R}_{\pi}^{-1}
    &=
    -b_i(\bp,t).
    \label{eq:rotation-b}
\end{align}
The corresponding relations for the creation operators are obtained by Hermitian conjugation. 
Since spatial rotations do not act on the flavor indices, the same relations hold for the flavor-basis operators.
We next consider the pair operators. For example,
\begin{align}
    B_i^\nu(\bp,t)
    =
    a_i(\bp,t)a_i(-\bp,t).
\end{align}
Using Eq.~\eqref{eq:rotation-a} and the fermionic anticommutation relation,
\begin{align}
    \mathcal{R}_{\pi}
    B_i^\nu(\bp,t)
    \mathcal{R}_{\pi}^{-1}
    &=
    -a_i(-\bp,t)a_i(\bp,t)
    \nonumber\\
    &=
    B_i^\nu(\bp,t).
\end{align}
The same relation holds for $B_i^{\bar{\nu}}(\bp,t)$.
Therefore, the Hamiltonian in the $(\bp,-\bp)$ sector is invariant under
the rotation,
\begin{align}
    \mathcal{R}_{\pi}
    H
    \mathcal{R}_{\pi}^{-1}
    =
    H.
    \label{eq:rotation-H}
\end{align}
The null lepton-number vacuum is defined by
\begin{align}
    a_i(\pm\bp,t)|\widetilde{0},t\rangle
    =
    b_i(\pm\bp,t)|\widetilde{0},t\rangle
    =
    0.
\end{align}
Since the rotated state satisfies the same annihilation conditions,
$\mathcal{R}_{\pi}|\widetilde{0},t\rangle$ can differ from $|\widetilde{0},t\rangle$ only by an overall phase. 
This phase is irrelevant for transition probabilities.
As a consequence of Eq.~\eqref{eq:rotation-H}, transition probabilities are invariant under a simultaneous rotation of all external momenta. 
For the one-particle process,
\begin{align}
    P_{\nu_\alpha(\bp)\to\nu_\beta(\bp)}(\bp,t)
    =
    P_{\nu_\alpha(-\bp)\to\nu_\beta(-\bp)}(-\bp,t).
    \label{eq:rotation-one}
\end{align}
The same applies to the three-particle processes,
\begin{align}
    &
    P\left[
    \nu_\alpha(\bp)
    \to
    \nu_\beta(\bp)
    \bar{\nu}_\gamma(\bp)
    \bar{\nu}_\delta(-\bp)
    \right]
    \nonumber\\
    &\qquad =
    P\left[
    \nu_\alpha(-\bp)
    \to
    \nu_\beta(-\bp)
    \bar{\nu}_\gamma(-\bp)
    \bar{\nu}_\delta(\bp)
    \right],
    \label{eq:rotation-antipair}
\end{align}
and
\begin{align}
    &
    P\left[
    \nu_\alpha(\bp)
    \to
    \nu_\beta(\bp)
    \nu_\gamma(\bp)
    \nu_\delta(-\bp)
    \right]
    \nonumber\\
    &\qquad =
    P\left[
    \nu_\alpha(-\bp)
    \to
    \nu_\beta(-\bp)
    \nu_\gamma(-\bp)
    \nu_\delta(\bp)
    \right].
    \label{eq:rotation-nupair}
\end{align}
Possible signs arising from the reordering of fermionic operators affect only the overall phase of the amplitude and therefore cancel in the corresponding probability. 
This rotational symmetry is useful when discussing the CP-conjugate processes. 
Since CP reverses all momenta, the resulting momentum configuration can be rotated back to the original orientation without changing the transition probability. 
Therefore, the momentum reversal associated with the CP transformation does not introduce any additional dynamical effect.

\end{appendices}

%
\end{document}